\RequirePackage[T1]{fontenc}
\documentclass[12pt]{article}
\pdfoutput=1 
\usepackage[height=8.85in,width=6.45in]{geometry}

\usepackage{pifont}

\usepackage[utf8]{inputenc}
\usepackage{amsmath}
\usepackage{amssymb}
\usepackage{mathtools}
\numberwithin{equation}{section}
\usepackage{slashed}
\usepackage{braket}
\usepackage[svgnames]{xcolor}
\usepackage[colorlinks,linktocpage=true,citecolor=DarkGreen,linkcolor=FireBrick]{hyperref}
\usepackage{cite}
\usepackage{graphicx}
\usepackage{tikz}
\usetikzlibrary{decorations.markings}
\usepackage{tikz-cd}
\usepackage{times}
\usepackage[scaled]{couriers}
\usepackage{bm}
\usepackage{subfig}
\usepackage{mathrsfs}
\usepackage{amsthm}
\usepackage{array}
\usepackage{booktabs}
\usetikzlibrary{arrows.meta}
\usepackage{tikz}
\usetikzlibrary{arrows.meta}

\usepackage{xcolor}
\usepackage{mdframed}

\renewenvironment{figure}[1][]{
  \begin{originalfigure}[#1]
    \begin{mdframed}[linecolor=black!0,backgroundcolor=black!1]
}{
    \end{mdframed}
  \end{originalfigure}
}

\theoremstyle{plain}

\theoremstyle{definition}

\def\Re{\mathop{\mathrm{Re}}}
\def\Im{\mathop{\mathrm{Im}}}

\usepackage{slashed}

\def\U{\mathrm{U}}

\def\SO{\mathrm{SO}}

\def\SL{\mathrm{SL}}

\def\beq#1\eeq{\begin{align}#1\end{align}}

\usepackage[all]{xy}

\begin{document}

\begin{titlepage}

\begin{flushright}
    OU-HET-1337 \\ STUPP-26-309
\end{flushright}

\vskip 3cm

\begin{center}

\resizebox{\textwidth}{!}{%
  \bfseries A string-theoretic origin of ModMax%
}\par

\vskip 1.5cm

\Large Naoto Kan$^{a}$, Soichiro Shimamori$^{b}$ and Kentaroh Yoshida$^{c}$
\vskip 1cm
\normalsize 
\begin{tabular}{ll}
\it{a} & \it{Department of Physics, The University of Osaka, Toyonaka, Osaka 560-0043, Japan},\\
\it{b} & \it{SISSA, Via Bonomea 265, 34136 Trieste, Italy,}\\
\it{c} & \it{Graduate School of Science and Engineering, Saitama University,} \\
&\it{255 Shimo-Okubo, Sakura-ku, Saitama 338-8570, Japan.}\\
\end{tabular}

\vskip 1cm

\end{center}

\noindent
\begin{abstract}
ModMax theory is the maximally symmetric nonlinear extension of Maxwell theory that preserves conformal symmetry and electric--magnetic duality. Existing studies have predominantly followed bottom-up approaches, while an explicit top-down realization in string theory has remained elusive. In this work, we develop such a top-down scenario by constructing a classical realization of ModMax electrodynamics explicitly from an anti-D3-brane probe in a local warped type IIB flux background of the type introduced by Giddings, Kachru and Polchinski. The object of interest here is the gauge theory on the worldvolume of the probe. We show that there is a regime in which the approximations made in deriving this gauge theory are controlled. In this regime the theory reduces to ModMax, and the background axion--dilaton field gives a geometric interpretation of the deformation parameter. We also relate classical electric--magnetic duality to a combined symmetry of the probe and the underlying IIB background. The construction is a step toward a string-theoretic UV completion of ModMax electrodynamics.
\end{abstract}

\end{titlepage}

\setcounter{tocdepth}{3}


\tableofcontents


\section{Introduction}
\label{sec:introduction}

Heisenberg and Euler derived a nonlinear electromagnetic action in 1936 to describe the effect of virtual electrons and positrons on photons propagating in vacuum~\cite{Heisenberg:1936nmg}. In quantum electrodynamics (QED), integrating out the electron at one loop gives this action for photon energies well below the electron mass. In a weak field the expansion first departs from linear electrodynamics at fourth order in the field strength. These quartic terms describe light-by-light scattering, with coefficients fixed by the electron mass and charge. QED thus gives a microscopic account of Euler--Heisenberg electrodynamics at the scale where the photon effective theory breaks down. A second example is Born--Infeld electrodynamics~\cite{Born:1934gh}, which arises from open strings at low energies when the fields vary slowly~\cite{Fradkin:1985qd}.

In 2020, Bandos, Lechner, Sorokin, and Townsend introduced ModMax electrodynamics by requiring the nonlinear equations of motion to preserve both conformal invariance and the continuous electric--magnetic duality of
the source-free Maxwell equations~\cite{Bandos:2020jsw} (see also~\cite{Kosyakov:2020wxv} for a simpler derivation). In four-dimensional Minkowski spacetime, the ModMax action is
\begin{align}
\label{eq:intro-modmax-action}
\mathcal S_{\mathrm{MM}}[A]
=\int \mathrm{d}^4x\,\left[
  \cosh\gamma\,S+\sinh\gamma\,\sqrt{S^2+P^2}
\right] ,
\end{align}
where $F_{\mu\nu}=\partial_\mu A_\nu-\partial_\nu A_\mu$ and
\begin{align}
\begin{aligned}
  S\coloneqq -\frac14 F_{\mu\nu}F^{\mu\nu}\, , \quad
  P\coloneqq -\frac14 F_{\mu\nu}\widetilde F^{\mu\nu}\, , \quad
  \widetilde F^{\mu\nu} \coloneqq \frac12\varepsilon^{\mu\nu\rho\sigma}F_{\rho\sigma}\, . 
\end{aligned}
\end{align}
The parameter $\gamma$ is dimensionless, and setting $\gamma=0$ gives Maxwell theory. For $\gamma\ne0$ the square root is nonanalytic at $S=P=0$. Rescaling all components of~$F_{\mu\nu}$ by the same factor scales both terms in the same way, quadratically. What needs a microscopic explanation is the presence of the nonlinear term even as the field is made arbitrarily weak.

The ultraviolet origin of ModMax electrodynamics is still an open question~\cite{Sorokin:2021tge}.\footnote{ModMax is the weak-field limit of a generalized Born--Infeld theory~\cite{Bandos:2020jsw}, for which Nastase has given a brane-like action~\cite{Nastase:2021ffq}.} What microscopic theory could give rise to ModMax? More specifically, how could one obtain it from string theory? Our starting point is an observation of Lechner et al.~\cite{Lechner:2022qhb}: one can couple a Maxwell field to an auxiliary axion--dilaton whose values lie on a circle in coupling space. We refer to the scalar $\vartheta(x)$ parametrizing this circle, of period $2\pi$, as the rotor field. The rotor field fixes both
the gauge kinetic coupling and the topological coupling in the auxiliary action:
\begin{align}
\label{eq:intro-rotor-action}
\mathcal S_{\mathrm{aux}}[A,\vartheta]
=\int \mathrm{d}^4x\,\left[
  \cosh\gamma\,S
  +\sinh\gamma\bigl(S\cos\vartheta+P\sin\vartheta\bigr)
\right].
\end{align}
The Euler--Lagrange equation for $\vartheta$ reduces to $S\sin\vartheta=P\cos\vartheta$, with no derivatives to solve for. For a non-null field the stable branch is $\vartheta_\star=\arg(S+\mathrm{i}P)$, since this is where $S\cos\vartheta+P\sin\vartheta$ is largest. At the maximum one obtains $\sqrt{S^2+P^2}$,
and the elimination gives~\eqref{eq:intro-modmax-action}. We review the mechanism in section~\ref{sec:modmax-auxiliary-angle}.

We obtain classical ModMax electrodynamics as a low-energy theory on a probe anti-D3-brane. For the ambient space we construct a local flux background of type IIB supergravity in the class of Giddings, Kachru, and Polchinski~\cite{Giddings:2001yu}. Solving the bulk field equations, we find that the warp factor $H$ has a ring of maxima of radius $r_0$, $0<r_0<1$. With the gauge field turned off, the energy of the anti-D3 probe is proportional to $H^{-1}$, with degenerate minima on that ring. Its worldvolume fields are a four-dimensional Maxwell field and six scalar coordinates transverse to the brane. In a weak field, radial displacements and displacements in the four directions transverse to the ring plane remain massive and can be neglected at sufficiently low energies. This leaves the coordinate $\psi(x)$ along the ring, a massless scalar when the field is zero. We identify it with the rotor, in the sense that the angle $\vartheta$ of~\eqref{eq:intro-rotor-action} is a function of $\psi$. With a slowly varying, non-null field on the brane, the leading term of the probe action at angular equilibrium is the ModMax action~\eqref{eq:intro-modmax-action}. Comparing coefficients in the two actions gives the following relation between $\gamma$ and the radius $r_0$ of the ring,
\begin{align}
\gamma=\log\!\left(\frac{1+r_0}{1-r_0}\right)\, .
\end{align}
The limit $r_0\to0$ gives $\gamma\to0$, and hence ordinary Maxwell theory on the brane. Under a classical electric--magnetic duality rotation of the gauge field, the probe moves to another point of the ring. The associated transformation of the bulk fields leaves both the warped metric and the fluxes invariant, placing the rotated probe in the same solution of type IIB supergravity.

The paper is organized as follows. In section~\ref{sec:modmax-auxiliary-angle} we review how elimination of an angle gives the ModMax square root, paying particular attention to the adiabatic condition when the angle is dynamical. In section~\ref{sec:iib-d3-probes} we derive the gauge action to quadratic order on an anti-D3-brane and exhibit a local warped flux solution whose probe energy has a ring of minima at zero field. We compute the position selected on that ring by a weak, non-null field and the resulting change in radius. The adiabatic gauge action is then ModMax, with a deformation fixed by the radius. The last part of the section gives the bulk transformation that realizes electric--magnetic duality. In section~\ref{sec:conclusions} we collect the main results of the construction and discuss the questions that it leaves open. In appendix~\ref{app:bosonic-stability} the coupled fluctuations of the position and gauge fields provide a quadratic stability check at the equilibrium selected by a weak, non-null field.

\section{ModMax electrodynamics and the compact rotor field}
\label{sec:modmax-auxiliary-angle}

In four-dimensional Minkowski spacetime with mostly-plus signature, the ModMax action is~\cite{Bandos:2020jsw} (see~\cite{Sorokin:2021tge} for a review)
\begin{align}\label{eq:modmax-action}
\mathcal S_{\rm MM}[A]
\coloneqq\int \mathrm d^4x\,\mathcal L_{\rm MM}(F)\, , \quad 
\mathcal L_{\rm MM}(F)
\coloneqq\cosh\gamma\,S+\sinh\gamma\,\sqrt{S^2+P^2}\, . 
\end{align}
Here $F_{\mu\nu}=\partial_\mu A_\nu-\partial_\nu A_\mu$ is the ordinary field strength, and
\begin{align}\label{eq:modmax-em-invariants}
S\coloneqq -\frac14 F_{\mu\nu}F^{\mu\nu}\, , \quad 
P\coloneqq -\frac14 F_{\mu\nu}\widetilde F^{\mu\nu}\, , \quad 
\widetilde F^{\mu\nu}
\coloneqq \frac12\varepsilon^{\mu\nu\rho\sigma}F_{\rho\sigma}\, . 
\end{align}
The dimensionless parameter $\gamma$ sets the strength of the deformation, with Maxwell theory at $\gamma=0$. Both terms, including the square root, are homogeneous of degree two in $F_{\mu\nu}$, so the deformation does not introduce a new scale. The classical equations of motion remain invariant under conformal transformations and continuous electric--magnetic duality rotations. ModMax can also be generated from the Maxwell theory by a marginal, root-$T\overline{T}$-like stress-tensor flow~\cite{Babaei-Aghbolagh:2022uij}, and its Born--Infeld-like generalization is obtained from it by an irrelevant $T\overline{T}$-like flow~\cite{Babaei-Aghbolagh:2022uij,Ferko:2022iru}.

To give ModMax a microscopic interpretation in string theory, we make the dependence on the gauge couplings explicit by introducing a compact angular field $\vartheta\sim\vartheta+2\pi$. We call it the rotor. Introducing the rotor allows us to write the ModMax action without a square root. Varying the rotor and substituting its classical solution recovers the square root in the ModMax action. We begin with a simple example from classical mechanics.

\subsection{Toy model: a planar oscillator coupled to a rotor}
\label{subsec:modmax-rotor}

To construct the analogue of~\eqref{eq:modmax-action}, we consider an isotropic harmonic oscillator moving in a plane. We denote its coordinates by $\boldsymbol q(t) \coloneqq(q_1(t),q_2(t))$ and choose unit mass and frequency. The analogues, for this system, of the Maxwell invariants $S$ and $P$ in~\eqref{eq:modmax-em-invariants} are
\begin{align}\label{eq:modmax-osc-invariants}
S_{\mathrm{o}} \coloneqq\frac12
  \bigl(\dot{\boldsymbol q}^{\,2}-\boldsymbol q^{\,2}\bigr)\, ,
\quad
P_{\mathrm{o}} \coloneqq \boldsymbol q\cdot\dot{\boldsymbol q}
  =\frac{\mathrm d}{\mathrm dt}\frac{\boldsymbol q^{\,2}}{2}\, .
\end{align}
The first quantity $S_{\mathrm{o}}$ is the usual oscillator Lagrangian. Its electromagnetic counterpart $S$ is the Maxwell Lagrangian density. The second quantity $P_{\mathrm{o}}$ is a total time derivative, reflecting the fact that $P$ is locally a total divergence for an Abelian gauge field.

We now couple the oscillator to a periodic angle $\vartheta\sim\vartheta+2\pi$ with moment of inertia $I$.
Taking $\gamma>0$ and writing $c_\gamma\coloneqq\cosh\gamma$ and $s_\gamma\coloneqq\sinh\gamma$, we choose the following Lagrangian for the pair,
\begin{align}\label{eq:modmax-rotor-parent}
L = \frac I2\dot\vartheta^2+c_\gamma S_{\mathrm{o}}
   +s_\gamma\bigl(S_{\mathrm{o}}\cos\vartheta
                  +P_{\mathrm{o}}\sin\vartheta\bigr)\, .
\end{align}
To eliminate the rotor classically, it's useful to introduce
\begin{align}
    R_{\mathrm{o}}\coloneqq\sqrt{S_{\mathrm{o}}^2+P_{\mathrm{o}}^2} \quad (R_{\rm o}>0)
\end{align}
and write
\begin{align}
S_{\mathrm{o}}+\mathrm{i}P_{\mathrm{o}}
=R_{\mathrm{o}}e^{\mathrm{i}\alpha_{\mathrm{o}}}\, . 
\end{align}
The equation of motion with respect to $\vartheta$ is
\begin{align}\label{eq:modmax-rotor-eom}
I\ddot\vartheta
&=s_\gamma\bigl(-S_{\mathrm{o}}\sin\vartheta
                  +P_{\mathrm{o}}\cos\vartheta\bigr)
 =-s_\gamma R_{\mathrm{o}}
   \sin(\vartheta-\alpha_{\mathrm{o}})\, .
\end{align}
The angular potential at fixed oscillator position and velocity is $-s_\gamma\bigl(S_{\mathrm{o}}\cos\vartheta+P_{\mathrm{o}}\sin\vartheta\bigr)$. The branch that minimizes it is
\begin{align}\label{eq:modmax-rotor-saddle}
\vartheta_\star&=\alpha_{\mathrm{o}}\pmod{2\pi}\, ,
\quad
-\left.\frac{\partial^2 L}{\partial\vartheta^2}\right|_{\vartheta_\star}
=s_\gamma R_{\mathrm{o}}\, .
\end{align}
At finite $I$, the minimum $\vartheta_\star(t)=\alpha_{\mathrm{o}}(t)$ moves as the oscillator follows its trajectory. For a small displacement $\delta\vartheta\coloneqq \vartheta-\alpha_{\mathrm{o}}$ from that instantaneous minimum, the linearized form of~\eqref{eq:modmax-rotor-eom} is
\begin{align}\label{eq:modmax-rotor-linearized}
\ddot{\delta\vartheta}+\omega_\vartheta^2\,\delta\vartheta
=-\ddot\alpha_{\mathrm{o}}\, ,
\quad
\omega_\vartheta^2\coloneqq \frac{s_\gamma R_{\mathrm{o}}}{I}\, .
\end{align}
Here $\omega_\vartheta$ is the frequency of small angular oscillations. We introduce $\Omega$ as the characteristic rate of change of $R_{\mathrm{o}}$ and $\alpha_{\mathrm{o}}$. 
Provided $\omega_\vartheta$ is large relative to $\Omega$, the rotor can keep up with the motion of the minimum.\footnote{We suppose throughout that the fast oscillations have not been excited.} On dropping $\ddot{\delta\vartheta}$ one is left with $\delta\vartheta\simeq-\ddot\alpha_{\mathrm{o}}/\omega_\vartheta^2$. To lowest order we may simply put $\vartheta=\alpha_{\mathrm{o}}$. The identity $S_{\mathrm{o}}\cos\alpha_{\mathrm{o}}+P_{\mathrm{o}}\sin\alpha_{\mathrm{o}}=R_{\mathrm{o}}$ then reduces~\eqref{eq:modmax-rotor-parent} to
\begin{align}\label{eq:modmax-osc-effective}
L_{\mathrm{eff}}^{(0)}
&=c_\gamma S_{\mathrm{o}}
  +s_\gamma\sqrt{S_{\mathrm{o}}^2+P_{\mathrm{o}}^2}\, .
\end{align}
For finite $I$ the kinetic energy of the rotor contributes $I\dot\alpha_{\mathrm{o}}^{\,2}/2$ as the first correction.

The Lagrangian in~\eqref{eq:modmax-osc-effective} is the one found for the ModMax oscillator~\cite{Garcia:2022wad}. To see the connection with the field-theory Lagrangian~\eqref{eq:modmax-action}, it suffices to make the substitution $(S_{\mathrm{o}},P_{\mathrm{o}})\mapsto (S,P)$. The square root itself now has a mechanical meaning: once the rotor points along $(S_{\mathrm{o}},P_{\mathrm{o}})$, the projection on the rotor axis gives the full length of this vector.

\subsection{ModMax electrodynamics and the coupling circle}
\label{subsec:modmax-coupling-circle}

Let us make the same construction for the electromagnetic field. For the pair $(S_{\mathrm{o}},P_{\mathrm{o}})$ one must use the Maxwell invariants $(S,P)$ of \eqref{eq:modmax-em-invariants}; for the orientation of a mechanical rotor one must now use a periodic field $\vartheta(x)\sim\vartheta(x)+2\pi$. With these replacements the auxiliary Lagrangian density reads
\begin{align}\label{eq:modmax-auxiliary-lagrangian}
\mathcal L_{\mathrm{aux}}(F,\vartheta)
&=-\frac{f_\vartheta^2}{2}\partial_\mu \vartheta \partial^\mu \vartheta + c_\gamma S+s_\gamma\bigl(S\cos\vartheta+P\sin\vartheta\bigr)\, . 
\end{align}
In the adiabatic regime discussed in subsection~\ref{subsec:modmax-rotor}, the kinetic term can be neglected. For $R\coloneqq\sqrt{S^2+P^2}>0$, the angular potential at fixed $F$ is minimized by
\begin{align}\label{eq:modmax-auxiliary-saddle}
\cos\vartheta_\star&=\frac{S}{R}\, ,
\quad
\sin\vartheta_\star=\frac{P}{R}\, .
\end{align}
The angular coupling at this angle is $s_\gamma R$, which gives back the ModMax Lagrangian~\eqref{eq:modmax-action}. This is the auxiliary-field formulation of Lechner et al.~\cite{Lechner:2022qhb}. Auxiliary-field formulations of general duality-invariant nonlinear electrodynamics were developed in~\cite{Ivanov:2002ab,Russo:2025fuc}.

In four dimensions this angle determines both gauge couplings~\cite{Lechner:2022qhb}. Combining the couplings into $\tau\coloneqq\tau_1+\mathrm{i}\tau_2$, one has
\begin{align}\label{eq:modmax-axion-dilaton-couplings}
\mathcal L_{\mathrm{aux}}&=\tau_2 S+\tau_1 P\, , \quad 
\tau_1\coloneqq s_\gamma\sin\vartheta\, ,\quad 
\tau_2\coloneqq c_\gamma+s_\gamma\cos\vartheta\, .
\end{align}
In these conventions the Maxwell term carries the coefficient $\tau_2$ and the topological term carries $\tau_1$.
The inequality $\tau_2\geq e^{-\gamma}>0$ confines the couplings to the upper half-plane. Over a full period of $\vartheta$ we obtain
\begin{align}\label{eq:modmax-axion-dilaton-circle}
\tau_1^2+(\tau_2-c_\gamma)^2&=s_\gamma^2\, .
\end{align}
With respect to the hyperbolic metric
$\mathrm{d}s^2=(\mathrm{d}\tau_1^2+\mathrm{d}\tau_2^2)/\tau_2^2$,
this is a geodesic circle of radius $\gamma$ centered at $\mathrm{i}$. Indeed,
using $c_\gamma^2-s_\gamma^2=1$, we find \cite{Lechner:2022qhb}
\begin{align}\label{eq:modmax-axion-dilaton-distance}
\cosh d_{\mathbb H}(\tau,\mathrm{i})
&=\frac{\tau_1^2+\tau_2^2+1}{2\tau_2}
=c_\gamma\, , 
\end{align}
where $d_{\mathbb H}(\tau,\mathrm{i})$ is the geodesic distance between $\tau$ and $\mathrm i$ in the hyperbolic metric. For a fixed electromagnetic field $F$, the invariants $S$ and $P$ are fixed. The Lagrangian density at each point on the coupling circle is
\begin{align}
\tau_2 S+\tau_1 P
&=c_\gamma S+s_\gamma(S\cos\vartheta+P\sin\vartheta)\, .
\end{align}
Writing $S=R\cos\alpha$ and $P=R\sin\alpha$ with $R=\sqrt{S^2+P^2}>0$, we can express the angular term as
$s_\gamma R\cos(\vartheta-\alpha)$. Since $s_\gamma R>0$, the stable branch is $\vartheta_\star=\alpha\pmod{2\pi}$, as in~\eqref{eq:modmax-rotor-saddle}. Evaluating the Lagrangian on this branch gives
\begin{align}
\max_{\vartheta}\bigl(\tau_2 S+\tau_1 P\bigr)
&=c_\gamma S+s_\gamma\sqrt{S^2+P^2}
=\mathcal L_{\rm MM}(F)\, ,
\end{align}
which recovers the ModMax Lagrangian in \eqref{eq:modmax-action}.

\section{A string realization of ModMax on an anti-D3-brane}
\label{sec:iib-d3-probes}

A string derivation of ModMax electrodynamics requires a realization of the auxiliary-angle action~\eqref{eq:modmax-auxiliary-lagrangian}. We first outline how the angle and gauge field arise on the brane.

The worldvolume of an isolated D3 or anti-D3 in flat type IIB string theory supports a $\U(1)$ gauge field in four dimensions, and the isolated brane is stable~\cite{Polchinski:1995mt,Cederwall:1996pv}. To realize the rotor, we construct a local supergravity solution in the warped flux class of Giddings, Kachru and Polchinski~\cite{Giddings:2001yu}. When neither an electric nor a magnetic
field is present on the brane, the position dependence of the potential comes from the brane tension and the coupling to the Ramond--Ramond four-form. Their contributions cancel for the D3 and add for the anti-D3~\cite{Kachru:2002gs,Kachru:2003sx}. The classical type IIB equations can be solved for the warp factor~$H$. For a range of background parameters
the maxima lie on a circle of radius $r_0$, where the flux-sourced and harmonic parts of $H$ have balancing radial gradients. The potential of the anti-D3 is $2T_3/H$, with brane tension $T_3$. All points of the circle are degenerate minima, with positive curvature radially and in the four directions transverse to its plane.

The five scalars normal to the ring remain massive in a weak field on the anti-D3-brane. At energies far below their masses, only the $\U(1)$ gauge field and the periodic position $\psi(x)$ along the ring remain. After a constant rescaling of the gauge field, the gauge couplings induced by the dilaton and axion at the brane position take the form $\tau_2$ and $\tau_1$ of~\eqref{eq:modmax-axion-dilaton-couplings}, with the rotor angle $\vartheta$ a function of $\psi$. This dependence on position is familiar from F-theory: the axion--dilaton sets the gauge coupling of a probe D3-brane at each point along its path~\cite{Vafa:1996xn,Banks:1996nj}. In Appendix~\ref{app:bosonic-stability} we consider simultaneous fluctuations of the embedding and the gauge field about the point selected by a sufficiently weak, non-null field and find that the equilibrium is stable at quadratic order.

The probe expansion to second order in the electromagnetic field is given in subsection~\ref{subsec:warped-probe-action}. Subsection~\ref{subsec:explicit-local-ring} gives the local flux solution and its
ring radius. We compute the angle and radial shift in a weak non-null field in subsection~\ref{subsec:angular-alignment}. From the adiabatic probe Lagrangian in subsection~\ref{subsec:matching-modmax}
we read off the ModMax parameter $\gamma$ via $r_0=\tanh(\gamma/2)$. Subsection~\ref{subsec:iib-em-duality} gives the bulk realization of classical worldvolume electric--magnetic duality.

\subsection{An anti-D3 probe with a weak worldvolume electromagnetic field}
\label{subsec:warped-probe-action}
We consider bosonic backgrounds of ten-dimensional type IIB supergravity in the Einstein frame~\cite{Schwarz:1983qr}, and set the gravitini and dilatini to zero. 
We write the coordinates as $X^M=(x^\mu,y^m)$, where $\mu=0,\ldots,3$ labels the spacetime directions and $m=1,\ldots,6$ labels the internal directions. The Neveu--Schwarz fields are the metric $G^{\mathrm E}_{MN}$, the dilaton $\phi$, and the two-form potential $B_2$. The Ramond--Ramond sector contains the axion $C_0$, with field strength $F_1=\mathrm{d}C_0$, and the two-form and four-form potentials $C_2$ and $C_4$. Following Giddings, Kachru, and Polchinski~\cite{Giddings:2001yu}, we define the axion--dilaton and the three-form field strengths by
\begin{align}\label{eq:iib-axion-dilaton-flux}
\begin{aligned}
  H_3 \coloneqq \mathrm{d}B_2\, , \quad 
  F_3 \coloneqq \mathrm{d}C_2\, , \quad 
  \tau_{\mathrm{IIB}} \coloneqq C_0+\mathrm{i}e^{-\phi}\, , \quad 
  G_3 \coloneqq F_3-\tau_{\mathrm{IIB}}H_3 \, . 
\end{aligned}
\end{align}
The real forms $H_3$ and $F_3$ are closed on our local patch. Their complex combination obeys
\begin{align}
    \mathrm{d}G_3=-\mathrm{d}\tau_{\mathrm{IIB}}\wedge H_3\, . 
\end{align}
The gauge-invariant field strength of $C_4$ and its self-duality condition are
\begin{align}\label{eq:iib-five-form}
  \widetilde F_5 \coloneqq \mathrm{d}C_4
    -\frac12 C_2\wedge H_3+\frac12 B_2\wedge F_3\, , \quad
  \star_{10}\widetilde F_5=\widetilde F_5 \, . 
\end{align}
The star $\star_{10}$ refers to the Einstein-frame metric. With no localized source present, the Bianchi identity is $\mathrm{d}\widetilde F_5=H_3\wedge F_3$.

Four-dimensional Poincar\'e invariance requires the scalars to depend only on $y$ and the three-form fluxes to be internal. We adopt the following ansatz for the warped line element and the spacetime part of the four-form~\cite{Giddings:2001yu},
\begin{align}
  \mathrm{d}s^2_{10,\mathrm E}
  &=H(y)^{-1/2}\eta_{\mu\nu}\mathrm{d}x^\mu\mathrm{d}x^\nu
   +H(y)^{1/2}\widetilde g_{mn}(y)\mathrm{d}y^m\mathrm{d}y^n \, , 
  \label{eq:probe-warped-metric}\\
  C_4\big|_{\parallel}
  &=a_4(y)\,\mathrm{vol}_4\, , \quad
  \mathrm{vol}_4\coloneqq\mathrm{d}x^0\wedge\mathrm{d}x^1
                    \wedge\mathrm{d}x^2\wedge\mathrm{d}x^3 \, . 
  \label{eq:probe-c4-background}
\end{align}
We choose $\eta_{\mu\nu}=\operatorname{diag}(-1,1,1,1)$ and the orientation $\varepsilon_{0123}=+1$, and denote the warp factor by $H>0$ and the unwarped internal metric by $\widetilde g_{mn}$. Our backgrounds have imaginary self-dual three-form flux $G_3$, namely $\star_6 G_3=\mathrm{i}G_3$ with $\star_6$ taken with respect to the metric $\widetilde g_{mn}$.

In static gauge, the embedding map is $\iota:x\mapsto(x,Y(x))$. The components $Y^m(x)$ are the six position fields. With pullback denoted by $\iota^*$, the metric induced on the probe is $h=\iota^*G^{\mathrm E}$ and the axion--dilaton there is $\iota^*\tau_{\mathrm{IIB}}=\tau_{\mathrm{IIB}}(Y(x))$. The worldvolume $\U(1)$ gauge potential $\mathsf A$ has curvature $\mathsf F=\mathrm{d}\mathsf A$ in open-string units~\cite{Cederwall:1996pv}. In terms of the inverse fundamental string tension $\lambda=2\pi\alpha'$ the normalization appropriate to $S$ and $P$ of~\eqref{eq:modmax-em-invariants} is
\begin{align}
    F=\lambda\sqrt{T_3}\,\mathsf F\, . 
\end{align}
On the probe worldvolume $\Sigma_4$, the gauge-invariant two-form is
\begin{align}\label{eq:probe-invariant-two-form}
  \mathcal F \coloneqq \lambda\mathsf F-\iota^*B_2
  =\frac{F}{\sqrt{T_3}}-\iota^*B_2 \, .
\end{align}

The bosonic action of the anti-D3 probe is the sum of a Dirac--Born--Infeld term and a Wess--Zumino term~\cite{Cederwall:1996pv}:
\begin{align}
\label{eq:probe-dbi-wz-action}
\begin{aligned}
    \mathcal S_{\overline{\mathrm{D3}}}
&=\mathcal S_{\mathrm{DBI}}+\mathcal S_{\mathrm{WZ}} \\
  \mathcal S_{\mathrm{DBI}}
  &=-T_3\int_{\Sigma_4}\mathrm{d}^4x\,
    \sqrt{-\det\!\left(h_{\mu\nu}
       +e^{-\phi(Y)/2}\mathcal F_{\mu\nu}\right)} \, ,\\
  \mathcal S_{\mathrm{WZ}}
  &=-T_3\int_{\Sigma_4}\left[
    \iota^*\!\left(C_4+\tfrac12 B_2\wedge C_2\right)
    +\iota^*C_2\wedge\mathcal F
    +\tfrac12 C_0(Y)\,\mathcal F\wedge\mathcal F
    \right] \, .
\end{aligned}
\end{align}
A D3-brane has charge equal to its tension, whereas an anti-D3-brane has charge $-T_3$~\cite{Kachru:2002gs,Kachru:2003sx}. This fixes the overall sign of $\mathcal S_{\mathrm{WZ}}$. The four-form potential in the Wess--Zumino term of~\cite{Cederwall:1996pv} has field strength $\widetilde F_5+H_3\wedge C_2$~\cite[Eq.~(3.11)]{Cederwall:1996pv}, which by~\eqref{eq:iib-five-form} equals $\mathrm{d}\!\left(C_4+\tfrac12 B_2\wedge C_2\right)$. Its pullback therefore gives the first term of $\mathcal S_{\mathrm{WZ}}$.

We shall expand about a given bulk solution, assigning first order to both the brane field strength $\mathsf F_{\mu\nu}$ and each transverse velocity or gradient $\partial_\mu Y^m$. To do the expansion to second order we first pull the metric back along $y^m=Y^m(x)$, which gives for~\eqref{eq:probe-warped-metric}
\begin{align}\label{eq:probe-induced-metric}
  h_{\mu\nu}
  &=H(Y)^{-1/2}\eta_{\mu\nu}
    +H(Y)^{1/2}\widetilde g_{mn}(Y)
       \partial_\mu Y^m\partial_\nu Y^n \, .
\end{align}
The argument of the bulk fields in this formula is $Y(x)$. We raise a worldvolume index using $\eta^{\mu\nu}$.

Upon extracting $H^{-1/2}$ from every row of the DBI matrix, its dependence on the embedding gradients and the gauge field can be read off from
\begin{align*}
  h_{\mu\nu}+e^{-\phi/2}\mathcal F_{\mu\nu}
  =H^{-1/2}\left[
    \eta_{\mu\nu}+H\widetilde g_{mn}\partial_\mu Y^m\partial_\nu Y^n
    +H^{1/2}e^{-\phi/2}\mathcal F_{\mu\nu}
    \right] \, .
\end{align*}
In squaring the electromagnetic contribution one encounters $F^\mu{}_\nu F^\nu{}_\mu=-F_{\mu\nu}F^{\mu\nu}$, the minus sign following from the order of the contracted indices. The square root of the determinant consequently reads
\begin{align}\label{eq:probe-determinant-expanded}
  \sqrt{-\det\!\left(h+e^{-\phi/2}\mathcal F\right)}
  &=H^{-1}\left[
    1+\frac{H}{2}\widetilde g_{mn}\partial_\mu Y^m\partial^\mu Y^n
     +\frac{H e^{-\phi}}{4T_3}F_{\mu\nu}F^{\mu\nu}
    \right]+\cdots \, .
\end{align}
There is an overall $H^{-1}$ from taking the square root of the determinant in four dimensions. It cancels $H$ for both kinetic terms. Every term in the remainder has total order three or more when expanded in the field strength $F$ and the gradients $\partial Y$.

The Wess--Zumino term is simpler at this order: only the parallel part of $C_4$ and the axion coupling survive. For our choice of orientation we have $F\wedge F=2P\,\mathrm{vol}_4$, fixing the axion contribution to the anti-D3 Lagrangian to be $-C_0(Y)P$. Adding the DBI and Wess--Zumino contributions, we obtain
\begin{align}
  \mathcal L_{\overline{\mathrm{D3}}}
  &=-V_{\overline{\mathrm{D3}}}(Y)
    -\frac{T_3}{2}\widetilde g_{mn}(Y)
       \partial_\mu Y^m\partial^\mu Y^n
    +e^{-\phi(Y)}S-C_0(Y)P+\cdots \, ,
  \label{eq:probe-leading-action}\\
  V_{\overline{\mathrm{D3}}}(Y)
  &=T_3\bigl[H(Y)^{-1}+a_4(Y)\bigr] \, .
  \label{eq:probe-static-potential}
\end{align}
For the Giddings--Kachru--Polchinski backgrounds used below, we fix the additive constant in $a_4$ so that~\cite[Eq.~(2.32)]{Giddings:2001yu}
\begin{align}
    a_4=H^{-1}\, . 
\end{align}
At zero field, the tension of the anti-D3-brane and its coupling to $C_4$ each contribute $T_3/H(Y)$ to its static energy. The resulting position-dependent potential  
\begin{align}
    V_{\overline{\mathrm{D3}}}(Y)=\frac{2T_3}{H(Y)}
\end{align}
allows the warped background to localize the probe, as we shall see below. A D3-brane has the same tension and the opposite Ramond--Ramond charge. The two contributions cancel at every $Y$, giving $V_{\mathrm{D3}}(Y)=0$ and leaving the D3-brane position unfixed~\cite{Kachru:2003sx}. This is why we use an anti-D3-brane in the construction.

To determine where the potential $2T_3/H$ localizes the anti-D3-brane, we turn to the type IIB field equations for the warped metric~\eqref{eq:probe-warped-metric}. We work on a patch without localized background sources and neglect the backreaction of the probe. The three-form Bianchi identities and the imaginary self-duality condition on $G_3$ read
\begin{align}
\label{eq:iib-isd-flux-conditions}
  \mathrm{d}F_3=0 \, ,\quad
  \mathrm{d}H_3=0 \, ,\quad
  \star_6G_3=\mathrm{i}G_3 \, .
\end{align}
For $a_4=H^{-1}$, these conditions also solve the three-form equation of motion~\cite[Eq.~(2.34)]{Giddings:2001yu}. The internal Einstein equation and the axion--dilaton equation then take the form~\cite[Eq.~(2.3) and Sec.~2.2.2]{Giddings:2001yu}
\begin{align}
  \widetilde R_{mn}
  &=\frac{\partial_m\tau_{\mathrm{IIB}}\,
           \partial_n\bar\tau_{\mathrm{IIB}}
         +\partial_n\tau_{\mathrm{IIB}}\,
           \partial_m\bar\tau_{\mathrm{IIB}}}
          {4(\operatorname{Im}\tau_{\mathrm{IIB}})^2} \, ,
  \label{eq:iib-internal-einstein}\\
  \widetilde\nabla^2\tau_{\mathrm{IIB}}
  &=\frac{\widetilde g^{mn}\partial_m\tau_{\mathrm{IIB}}\,
                            \partial_n\tau_{\mathrm{IIB}}}
          {\mathrm{i}\,\operatorname{Im}\tau_{\mathrm{IIB}}} \, .
  \label{eq:iib-axion-dilaton-eom}
\end{align}
Here $\widetilde R_{mn}$ and $\widetilde\nabla^2$ are the Ricci tensor and scalar Laplacian of $\widetilde g_{mn}$, which also raises internal indices. Note that imaginary self-duality gives $G_{mnp}G^{mnp}=0$, so the three-form source in the axion--dilaton equation vanishes.

The equation for $H$ follows from the five-form Bianchi identity. Substituting the self-dual five-form $\widetilde F_5=(1+\star_{10})[\mathrm{d}(H^{-1})\wedge\mathrm{vol}_4]$ into $\mathrm{d}\widetilde F_5=H_3\wedge F_3$ gives the equation for the warp factor on the internal space~\cite[Eqs.~(2.23), (2.29) and (2.32)]{Giddings:2001yu},
\begin{align}\label{eq:local-ring-warp-equation}
  -\widetilde\nabla^2 H
  &=\frac{G_{mnp}\bar G^{mnp}}
          {12\,\operatorname{Im}\tau_{\mathrm{IIB}}} \, .
\end{align}
For given $\widetilde g_{mn}$, $\tau_{\mathrm{IIB}}$, and three-form fluxes, this equation determines $H$ up to a harmonic function on the patch. In the next subsection we use this freedom to obtain a ring of minima for the anti-D3 potential.

\subsection{A local type IIB background with a ring of minima}
\label{subsec:explicit-local-ring}

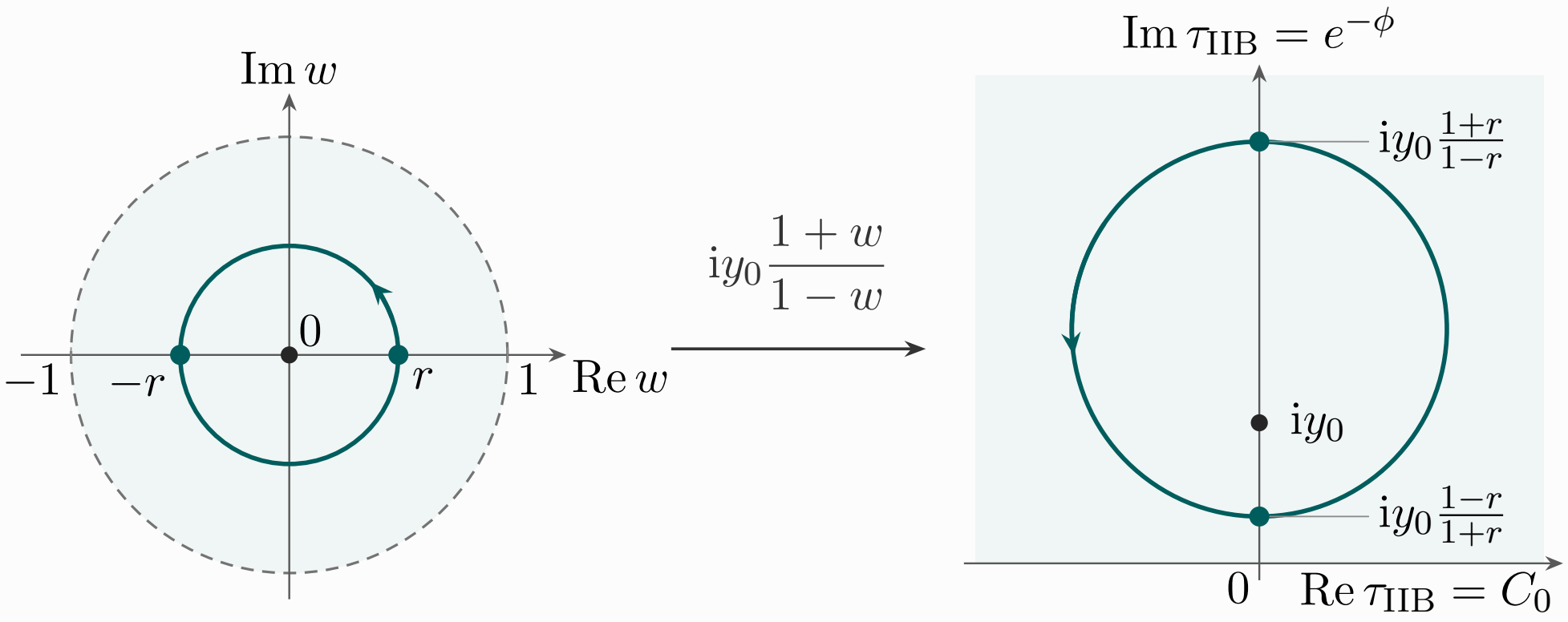
\begin{figure}
    \centering
\begin{tikzpicture}[
  font=\small,
  axis/.style={draw=black!65, line width=.45pt,
               -{Stealth[length=4.2pt,width=3.4pt]}},
  ring/.style={draw=cayleyCurve, line width=1.05pt},
  directed ring/.style={ring, -{Stealth[length=5.3pt,width=4.5pt]}},
  guide/.style={draw=black!45, line width=.35pt},
  open point/.style={circle, draw=cayleyCurve, fill=white, line width=.8pt,
                     inner sep=0pt, minimum size=4.7pt},
  solid point/.style={circle, fill=cayleyCurve, inner sep=0pt, minimum size=4.7pt},
  origin point/.style={circle, fill=black!85, inner sep=0pt, minimum size=4pt}
]
  \colorlet{cayleyCurve}{teal!73!black}
  \colorlet{cayleyTint}{cayleyCurve!6!white}
  \def\diskRadius{0.5}
  \pgfmathsetmacro{\imageCenter}{(1+\diskRadius^2)/(1-\diskRadius^2)}
  \pgfmathsetmacro{\imageRadius}{2*\diskRadius/(1-\diskRadius^2)}

  \begin{scope}[scale=1.8]
    \fill[cayleyTint] (0,0) circle[radius=1cm];
    \draw[draw=black!55, densely dashed, line width=.6pt]
      (0,0) circle[radius=1cm];
    \draw[axis] (-1.23,0) -- (1.27,0)
      node[below right, inner sep=1pt] {$\operatorname{Re}w$};
    \draw[axis] (0,-1.12) -- (0,1.20)
      node[above, inner sep=2pt] {$\operatorname{Im}w$};
    \draw[ring] (0,0) circle[radius=\diskRadius cm];
    \draw[directed ring] (20:\diskRadius)
      arc[start angle=20,end angle=42,radius=\diskRadius cm];

    \foreach \edge in {-1,1}
      \draw[guide] (\edge,-.035) -- (\edge,.035);
    \node[below left, inner sep=2pt]  at (-1,0) {$-1$};
    \node[below right, inner sep=2pt] at (1,0) {$1$};
    \node[solid  point]   at (-\diskRadius,0) {};
    \node[origin point] at (0,0) {};
    \node[solid point]  at (\diskRadius,0) {};
    \node[below left,  inner sep=3pt] at (-\diskRadius,0) {$-r$};
    \node[above right, inner sep=2pt] at (0,0) {$0$};
    \node[below right, inner sep=3pt] at (\diskRadius,0) {$r$};
  \end{scope}

  \draw[black!80, line width=.7pt, -{Stealth[length=5pt]}]
    (3.15,.05) -- (5.25,.05)
    node[midway, above=4pt] {$\displaystyle \mathrm{i}y_0\frac{1+w}{1-w}$};

  \begin{scope}[shift={(8.0,-1.72)}, scale=1.16]
    \fill[cayleyTint] (-2.02,0) rectangle (2.02,3.47);
    \draw[axis] (-2.10,0) -- (2.16,0)
      node[below left, inner sep=2pt] {$\operatorname{Re}\tau_{\mathrm{IIB}}=C_0$};
    \draw[axis] (0,-.12) -- (0,3.55)
      node[above, inner sep=2pt] {$\operatorname{Im}\tau_{\mathrm{IIB}}=e^{-\phi}$};
    \node[below left, inner sep=2pt] at (0,0) {$0$};
    \draw[ring] (0,\imageCenter) circle[radius=\imageRadius cm];
    \draw[directed ring] plot[domain=20:42, samples=16, variable=\ang]
      ({-2*\diskRadius*sin(\ang)/(1-2*\diskRadius*cos(\ang)+\diskRadius^2)},
       {(1-\diskRadius^2)/(1-2*\diskRadius*cos(\ang)+\diskRadius^2)});

    \coordinate (upper) at (0,{\imageCenter+\imageRadius});
    \coordinate (lower) at (0,{\imageCenter-\imageRadius});
    \draw[guide] (upper) -- (.78,{\imageCenter+\imageRadius})
      node[right, text=black, inner sep=2pt] {$\mathrm{i}y_0\frac{1+r}{1-r}$};
    \draw[guide] (lower) -- (.78,{\imageCenter-\imageRadius})
      node[right, text=black, inner sep=2pt] {$\mathrm{i}y_0\frac{1-r}{1+r}$};
    \node[solid point] at (upper) {};
    \node[solid point]  at (lower) {};
    \node[origin point] at (0,1) {};
    \node[right=3pt] at (0,1) {$\mathrm{i}y_0$};
  \end{scope}
\end{tikzpicture}
    \caption{The axion--dilaton profile~\eqref{eq:local-ring-axion-dilaton} maps the unit disk in the $w$-plane to the upper half-plane. In particular, a circle $|w|=r$ is mapped to a circle around $\mathrm{i}y_0$.}
    \label{fig:map}
\end{figure}
To see how the warp factor localizes the probe on a ring, we first set the worldvolume field to zero, so that $S=P=0$. With $a_4=H^{-1}$, the probe Lagrangian~\eqref{eq:probe-leading-action} reduces to
\begin{align}\label{eq:local-ring-position-lagrangian}
  \left.\mathcal L_{\overline{\mathrm{D3}}}\right|_{F=0}
   =-\frac{2T_3}{H(Y)}
    -\frac{T_3}{2}\widetilde g_{mn}(Y)
       \partial_\mu Y^m\partial^\mu Y^n+\cdots \, .
\end{align}
The static potential is $2T_3/H$, so we seek a warp factor whose local maxima form a ring of equilibrium positions for the probe.

Let $(w,u,v)$ be complex coordinates on a patch transverse to the brane. We take $w=r e^{\mathrm{i}\psi}$ on the unit disk, with $0\leq r<1$ and $\psi\sim\psi+2\pi$. We map this disk to the axion--dilaton upper half-plane with the holomorphic profile\footnote{Holomorphic axion--dilaton profiles are familiar from stringy cosmic strings and F theory~\cite{Greene:1989ya,Vafa:1996xn}, and warped backgrounds combining them with imaginary self-dual three-form flux were studied in~\cite{Grana:2001xn}.}
\begin{align}\label{eq:local-ring-axion-dilaton}
  \tau_{\mathrm{IIB}}(w)
  =\mathrm{i}y_0\,\frac{1+w}{1-w} \, ,
  \quad y_0=e^{-\phi(0)}>0 \, .
\end{align}
See also figure~\ref{fig:map} for an illustration.
For this profile, the pair of coefficients of $P$ and $S$ on the brane is
\begin{align}\label{eq:local-ring-gauge-couplings}
  \bigl(-C_0(w),e^{-\phi(w)}\bigr)
  =\frac{y_0}{|1-w|^2}\bigl(2r\sin\psi,\,1-r^2\bigr) \, .
\end{align}
As the brane goes once around $|w|=r$ at fixed $0<r<1$, its couplings trace the circle
\begin{align}\label{eq:local-ring-coupling-circle}
  C_0(w)^2+
  \left(e^{-\phi(w)}-y_0\frac{1+r^2}{1-r^2}\right)^2
  =\left(\frac{2y_0r}{1-r^2}\right)^2 \, .
\end{align}

The disk cannot remain flat with this choice of axion--dilaton, as one sees from the internal Einstein equation~\eqref{eq:iib-internal-einstein}. We let its metric depend on the radius alone, leaving both of the other complex planes flat, and write
\begin{align}\label{eq:local-ring-internal-metric}
  \mathrm{d}\widetilde s_6^2
   =W(r)\,\mathrm{d}w\,\mathrm{d}\bar w
    +\mathrm{d}u\,\mathrm{d}\bar u
    +\mathrm{d}v\,\mathrm{d}\bar v \, .
\end{align}
Using the convention $\mathrm{d}\widetilde s_6^2
=2\widetilde g_{i\bar j}\,\mathrm{d}z^i\mathrm{d}\bar z^{\bar j}$ in the complex
coordinates $z^i=(w,u,v)$, one finds for this K\"ahler
metric $\det(\widetilde g_{i\bar j})=W/8$. Since the only variation of $\tau_{\mathrm{IIB}}$ is with $w$, one component of the Einstein equation suffices:
\begin{align}
\label{eq:local-ring-ricci-check}
  \widetilde R_{w\bar w}
  &=-\partial_w\partial_{\bar w}\log W
   =\frac{|\partial_w\tau_{\mathrm{IIB}}|^2}
          {4(\operatorname{Im}\tau_{\mathrm{IIB}})^2}
   =\frac{1}{(1-r^2)^2} \, .
\end{align}
This equation fixes $W$ up to a harmonic function: $\log[W/(1-r^2)]$ is harmonic. A rotationally invariant harmonic function that is regular at $r=0$ is constant. We thus obtain
\begin{align}
    W(r)=L^2(1-r^2)\, , 
\end{align}
where $L^2=W(0)>0$. Equivalently, $W=(L^2/y_0)\operatorname{Im}\tau_{\mathrm{IIB}}\,|1-w|^2$, which is the local form of the metric familiar from stringy cosmic strings~\cite{Greene:1989ya}. Holomorphicity of $\tau_{\mathrm{IIB}}$ also ensures that the axion--dilaton equation~\eqref{eq:iib-axion-dilaton-eom} is satisfied. Its left-hand side is $4W^{-1}\partial_w\partial_{\bar w}\tau_{\mathrm{IIB}}=0$, while the right-hand side vanishes because it involves only $\widetilde g^{ww}=0$.

We require the flux to satisfy~\eqref{eq:iib-isd-flux-conditions} and, in addition, the source in~\eqref{eq:local-ring-warp-equation} to depend only on $r$. To arrange this, we write $r^2=w\bar w$ and define
\begin{align}\label{eq:local-ring-flux-functions}
  \beta\coloneqq\mathrm{d}\bar u\wedge\mathrm{d}v \, ,\quad
  a\coloneqq\frac{w}{1-r^2} \, ,\quad
  c\coloneqq\bar w a=\frac{r^2}{1-r^2} \, .
\end{align}
We package both real potentials, $C_2$ and $B_2$, into a single complex two-form,
\begin{align}\label{eq:local-ring-complex-potential}
  \mathcal C_2\coloneqq C_2-\mathrm{i}y_0B_2
  =A_{\mathrm f}\bigl(a\beta+\bar c\,\bar\beta\bigr) \, ,
\end{align}
with a nonzero real constant $A_{\mathrm f}$. Explicitly, $C_2=\operatorname{Re}\mathcal C_2$ and $B_2=-\operatorname{Im}\mathcal C_2/y_0$. It follows directly from $F_3=\mathrm{d}C_2$ and $H_3=\mathrm{d}B_2$ that both Bianchi identities in~\eqref{eq:iib-isd-flux-conditions} hold. For the complex field strength $G_3=F_3-\tau_{\mathrm{IIB}}H_3$ the corresponding identity reads $\mathrm{d}G_3=-\mathrm{d}\tau_{\mathrm{IIB}}\wedge H_3$. We shall also need the differentials of $a$ and $c$,
\begin{align}
  \mathrm{d}a-w\,\mathrm{d}c
  =\frac{\mathrm{d}w}{1-r^2} \, ,\quad
  \mathrm{d}\bar c-w\,\mathrm{d}\bar a
  =\frac{\bar w\,\mathrm{d}w}{1-r^2} \, .
\end{align}
Using $\mathrm{d}\beta=0$ and the axion--dilaton profile~\eqref{eq:local-ring-axion-dilaton}, we find
\begin{align}\label{eq:local-ring-explicit-g3}
  G_3
   =\frac{\mathrm{d}\mathcal C_2-w\,\mathrm{d}\overline{\mathcal C}_2}{1-w}
   =\frac{A_{\mathrm f}}{(1-w)(1-r^2)}
     \,\mathrm{d}w\wedge\bigl(\beta+\bar w\,\bar\beta\bigr) \, .
\end{align}
Both terms have type $(2,1)$. The K\"ahler form of the metric~\eqref{eq:local-ring-internal-metric} is
\begin{align}\label{eq:local-ring-kahler-form}
\begin{aligned}
  \widetilde J
  &\coloneqq\mathrm{i}\,\widetilde g_{i\bar j}\,
    \mathrm{d}z^i\wedge\mathrm{d}\bar z^{\bar j} \\
  &=\frac{\mathrm{i}}{2}\left[
      L^2(1-r^2)\,\mathrm{d}w\wedge\mathrm{d}\bar w
      +\mathrm{d}u\wedge\mathrm{d}\bar u
      +\mathrm{d}v\wedge\mathrm{d}\bar v
    \right] \, .
\end{aligned}
\end{align}
There is one leg of each term of $G_3$ in each of the $w,u,v$ planes. Each term of $\widetilde J$ occupies a whole plane, so at least one differential is repeated in the wedge product: $G_3$ is primitive, $\widetilde J\wedge G_3=0$. With the complex orientation, on a primitive $(2,1)$ form the internal star acts by multiplication by the imaginary unit, $\star_6G_3=\mathrm{i}G_3$~\cite{Grana:2000jj,Giddings:2001yu}. This gives precisely the last equation of~\eqref{eq:iib-isd-flux-conditions}, and taking $a_4=H^{-1}$ then gives the flux equation~\cite[Secs.~2.2.2 and~2.2.3]{Giddings:2001yu}.

To use~\eqref{eq:local-ring-warp-equation} we need the norm of the flux just found. A contraction of $G_3$ with its conjugate yields
\begin{align}\label{eq:local-ring-flux-norm}
  G_{mnp}\bar G^{mnp}
   =\frac{48A_{\mathrm f}^{\,2}(1+r^2)}
          {W(r)\,|1-w|^2(1-r^2)^2} \, .
\end{align}
Although $|1-w|^{-2}$ still depends on $\psi$, it occurs in $\operatorname{Im}\tau_{\mathrm{IIB}}=y_0(1-r^2)/|1-w|^2$ as well and drops out of their ratio. We are left with the radial source in~\eqref{eq:local-ring-warp-equation},
\begin{align}\label{eq:local-ring-warp-source}
  -\widetilde\nabla^2H
=J(r) \, ,\quad
  J(r)\coloneqq J_0\frac{1+r^2}{(1-r^2)^4} \, ,\quad
  J_0\coloneqq\frac{4A_{\mathrm f}^{\,2}}{y_0L^2}>0 \, .
\end{align}
Since rotations of the $w$-plane preserve both the metric and the source, we can consistently take the warp factor $H$ to be independent of $\psi$. Although the gauge couplings vary around the circle at fixed $r,u,v$ according to~\eqref{eq:local-ring-gauge-couplings}, the zero-field static energy $2T_3/H$ is constant along it. Such a circle minimizes the energy only if $H$ also has a radial maximum and a maximum in the $u,v$ planes.

We take the warp factor to have the form
\begin{align}\label{eq:local-ring-warp-ansatz}
  H(r,u,v)
  =H_c+h(r)-b\bigl(|u|^2+|v|^2\bigr) \, ,\quad b>0 \, ,
\end{align}
where $H_c$ is a constant. Substituting this ansatz into the warp equation~\eqref{eq:local-ring-warp-source} gives
\begin{align}\label{eq:local-ring-radial-equation}
  \frac{\mathrm{d}}{\mathrm{d}r}\bigl(rh'(r)\bigr)
  &=rW(r)\bigl[8b-J(r)\bigr]
   =L^2r\left[8b(1-r^2)-\frac{J_0(1+r^2)}{(1-r^2)^3}\right] \, .
\end{align}
Requiring regularity at $r=0$ and absorbing the additive constant of $h$ into $H_c$ so that $h(0)=0$, we find
\begin{align}\label{eq:local-ring-explicit-warp}
  H(r,u,v)
  &=H_c+L^2\left[
    2br^2-\frac{b}{2}r^4-\frac{J_0}{4}\frac{r^2}{1-r^2}
  \right]-b\bigl(|u|^2+|v|^2\bigr) \, .
\end{align}
We choose $H_c>0$ so that $H$ is positive near the probe.

\begin{figure}[t]
  \centering
  \includegraphics{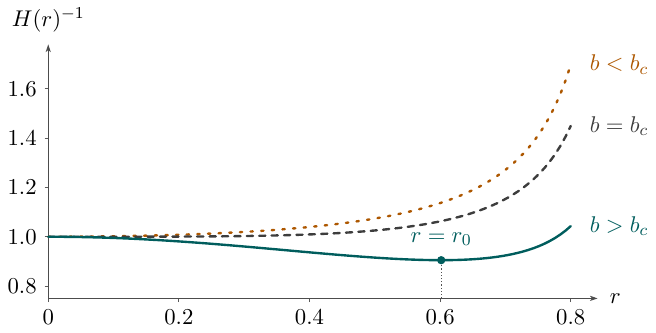}
  \caption{Radial profiles $H(r)^{-1}=H(r,0,0)^{-1}$ on $0\leq r\leq0.8$,
    with $H_c=L^2J_0=1$ and $b/b_c=1/4,\,1,\,3$. The dot marks the
    minimum at $r_0\simeq0.602$ for $b=3b_c$. Similar profiles occur for other choices of parameters.}
  \label{fig:local-ring-warp-profiles}
\end{figure}

For $b>0$, $H^{-1}$ is minimized at $u=v=0$ for any fixed $r$. A ring of radius $r_0$ then requires $h'(r_0)=0$, or
\begin{align}\label{eq:local-ring-radius}
  4b(2-r_0^2)(1-r_0^2)^2=J_0 \, .
\end{align}
The function plotted in Fig.~\ref{fig:local-ring-warp-profiles} is $H(r,0,0)^{-1}=(H_c+h(r))^{-1}$. Viewed as a function of $r$, the left-hand side of~\eqref{eq:local-ring-radius} decreases monotonically from $8b$ at $r=0$ to zero as $r\to1^-$, and $h'(r)$ is positive (negative) where it is larger (smaller) than $J_0$. A root therefore exists if and only if $b$ exceeds the critical value $b_c\coloneqq J_0/8$. If $0<b\leq b_c$, the origin is a minimum, quadratic for $b<b_c$ and quartic for $b=b_c$. If $b>b_c$, the minimum occurs instead at the unique root $r_0\in(0,1)$ of~\eqref{eq:local-ring-radius}. At zero field the minima of $2T_3/H$ therefore form the ring
\begin{align}\label{eq:local-ring-location}
  w=r_0 e^{\mathrm{i}\psi} \, ,\quad u=v=0 \, ,\quad
  \psi\sim\psi+2\pi \, .
\end{align}

Suppose $b>b_c$. There are five ways to move off the ring~\eqref{eq:local-ring-location}, a displacement $\delta r$ in its plane or one along either real direction in the $u$ and $v$ planes. From $h''(r_0)<0$ and $b>0$ we see that the energy $2T_3/H$ grows quadratically for all five. The five corresponding worldvolume scalars are massive. The energy does not depend on position around the ring at zero field, leaving $\psi(x)$ massless.

Well below these five masses, we can set the heavy coordinates to their equilibrium values in~\eqref{eq:probe-leading-action}, i.e., use $w(x)=r_0e^{\mathrm{i}\psi(x)}$ and $u(x)=v(x)=0$. The metric~\eqref{eq:local-ring-internal-metric} gives the kinetic energy for the remaining motion; after subtracting the constant static energy the weak-field result is
\begin{align}\label{eq:local-ring-free-rotor}
\begin{aligned}
  \mathcal L_{\mathrm{free}}
   =-\frac12 f_\psi^2\,\partial_\mu\psi\,\partial^\mu\psi \, ,\quad
  f_\psi^2
   =T_3W(r_0)r_0^2=T_3L^2(1-r_0^2)r_0^2 \, .
\end{aligned}
\end{align}
This is the action of a free, massless angle $\psi\sim\psi+2\pi$. The freedom to choose any constant $\psi$ expresses the degeneracy of the ring.

\subsection{Equilibrium position of the brane in a weak electromagnetic field}
\label{subsec:angular-alignment}

In this subsection, we turn on a constant, weak field on the brane. Both $S$ and $P$ are of order $F^2$. The couplings in~\eqref{eq:probe-leading-action} can therefore be evaluated at the unperturbed location $r=r_0$, $u=v=0$.\footnote{With $\psi$ constant, the force due to $e^{-\phi}S-C_0P$ is
$O(F^2)$. This produces a shift $\delta r=O(F^2)$ in the radius. The first derivative of the static potential vanishes at $r_0$, so its change starts at second order in $\delta r$. The change in the electromagnetic term itself is $O(F^2\delta r)$, again of order $O(F^4)$.}
Adding the electromagnetic term in \eqref{eq:probe-leading-action} to the free rotor Lagrangian~\eqref{eq:local-ring-free-rotor} gives
\begin{align}\label{eq:local-ring-light-lagrangian}
  \mathcal L_{\mathrm{eff}}
   =\mathcal L_{\mathrm{free}}
    +e^{-\phi(r_0,\psi)}S-C_0(r_0,\psi)P+\cdots \, .
\end{align}
For fixed $S$ and $P$ with $S^2+P^2>0$, we first find the stable angle by maximizing the electromagnetic term along the circle~\eqref{eq:local-ring-coupling-circle}, as in the auxiliary rotor model~\cite[Eq.~(3.14)]{Lechner:2022qhb}. We then vary $r$ in~\eqref{eq:probe-leading-action} to determine the shift in the equilibrium radius.

For a constant embedding at $r=r_0$ we have $\partial_\mu\psi=0$. Using the profiles~\eqref{eq:local-ring-gauge-couplings} in~\eqref{eq:local-ring-light-lagrangian} gives
\begin{align}\label{eq:local-ring-angular-perturbation}
  \Delta\mathcal L(\psi)
   \coloneqq e^{-\phi(r_0,\psi)}S-C_0(r_0,\psi)P
   =y_0\frac{(1-r_0^2)S+2r_0P\sin\psi}
             {1-2r_0\cos\psi+r_0^2} \, .
\end{align}
At fixed $S$ and $P$, the angular potential is $-\Delta\mathcal L$. For example, an electric-type field ($P=0$, $S>0$) selects $\psi_\star=0$, while a magnetic-type field ($P=0$, $S<0$) selects $\psi_\star=\pi$.

For a general non-null field strength, we write $S+\mathrm{i}P=R e^{\mathrm{i}\alpha}$ with $R=\sqrt{S^2+P^2}>0$. Let $\vartheta$ be the polar angle of $(e^{-\phi},-C_0)$ about the Euclidean center of the circle~\eqref{eq:local-ring-coupling-circle}. From the axion--dilaton
profile~\eqref{eq:local-ring-axion-dilaton} we obtain
\begin{align}
  e^{\mathrm{i}\vartheta}
  &=\frac{e^{\mathrm{i}\psi}-r_0}{1-r_0e^{\mathrm{i}\psi}} \, ,
  \label{eq:local-ring-rotor-angle}\\
  \Delta\mathcal L
  &=\frac{y_0}{1-r_0^2}
    \bigl[(1+r_0^2)S+2r_0R\cos(\vartheta-\alpha)\bigr] \, .
  \label{eq:local-ring-angular-cosine}
\end{align}
The term $S\cos\vartheta+P\sin\vartheta$ has the positive coefficient $2y_0r_0/(1-r_0^2)>0$, corresponding to $s_\gamma$ of~\eqref{eq:modmax-auxiliary-lagrangian}. As in the planar-oscillator model~\eqref{eq:modmax-rotor-saddle}, maximizing $\Delta\mathcal L$ aligns the two directions, $(\cos\vartheta_\star,\sin\vartheta_\star)=(S,P)/R$, in agreement with~\eqref{eq:modmax-auxiliary-saddle}. Inverting the map~\eqref{eq:local-ring-rotor-angle} gives, to leading order in the weak field,
\begin{align}\label{eq:local-ring-pinned-angle}
  \vartheta_\star =\alpha\pmod{2\pi} \, ,\quad
  e^{\mathrm{i}\psi_\star}
  =\frac{r_0+e^{\mathrm{i}\alpha}}{1+r_0e^{\mathrm{i}\alpha}} \, .
\end{align}

We need the unrestricted probe action~\eqref{eq:probe-leading-action} to find the displacement in radius. Varying $w$ changes the axion and dilaton, whereas the minimum of $2T_3/H$ in the $u$ and $v$ directions stays at $u=v=0$. In the plane left over the static potential at zero field is $V_0(r)\coloneqq 2T_3/H(r,0,0)$. Holding $r$ fixed in a neighborhood of $r_0$, we can still reach the angular minimum $\vartheta=\alpha$. We therefore return to~\eqref{eq:local-ring-angular-cosine}, promote the radius in that expression from $r_0$ to $r$, and take its largest value as we go around the circle,
\begin{align}\label{eq:local-ring-maximized-coupling}
  \max_{\psi}\bigl[e^{-\phi(r,\psi)}S-C_0(r,\psi)P\bigr]
  &=y_0\frac{(1+r^2)S+2rR}{1-r^2} \, .
\end{align}

\begin{figure}
    \centering
\begin{tikzpicture}[
  font=\small, line cap=round,
  outward/.style={
    decoration={markings,mark=at position .62 with
      {\arrow{Straight Barb[length=3.6pt,width=5.4pt]}}},
    postaction={decorate}}]
  \definecolor{shiftRose}{HTML}{AB275F}
  \def\innerRadius{1.34cm}
  \def\outerRadius{2.12cm}
  \def\braneAngle{38}
  \coordinate (origin) at (0,0);
  \coordinate (on ring) at (\braneAngle:\innerRadius);
  \coordinate (probe) at (\braneAngle:\outerRadius);

  \foreach \ang in {0,90,135,180,225,270,315}{
    \draw[shiftRose!62, line width=.72pt, outward]
      (\ang:\innerRadius) -- (\ang:\outerRadius);
  }
  \draw[black!70, line width=1.05pt, dash pattern=on 0pt off 4pt]
    (origin) circle[radius=\innerRadius];
  \draw[shiftRose, line width=1pt] (origin) circle[radius=\outerRadius];

  \draw[black!78, line width=.7pt, -{Stealth[length=4pt]}, shorten >=1pt]
    (origin) -- node[midway, above left, inner sep=1.5pt] {$r_0$} (on ring);
  \draw[shiftRose, line width=1.1pt, outward]
    (on ring) -- node[midway, above left, inner sep=1.8pt] {$\delta r$} (probe);
  \fill[black!78] (origin) circle[radius=1.25pt]
    node[below left=2pt, inner sep=0pt] {$w=0$};
  \filldraw[fill=shiftRose, draw=white, line width=.65pt]
    (probe) circle[radius=2.7pt];
  \node[above right=3pt, inner sep=0pt] at (probe) {$(r_\star,\psi_\star)$};
\end{tikzpicture}
\caption{Radial displacement in the $w$-plane. The dotted ring shows the zero-field equilibrium positions. A weak, non-null worldvolume field shifts the equilibrium position outward by $O(F^2)$.}
    \label{fig:outward}
\end{figure}
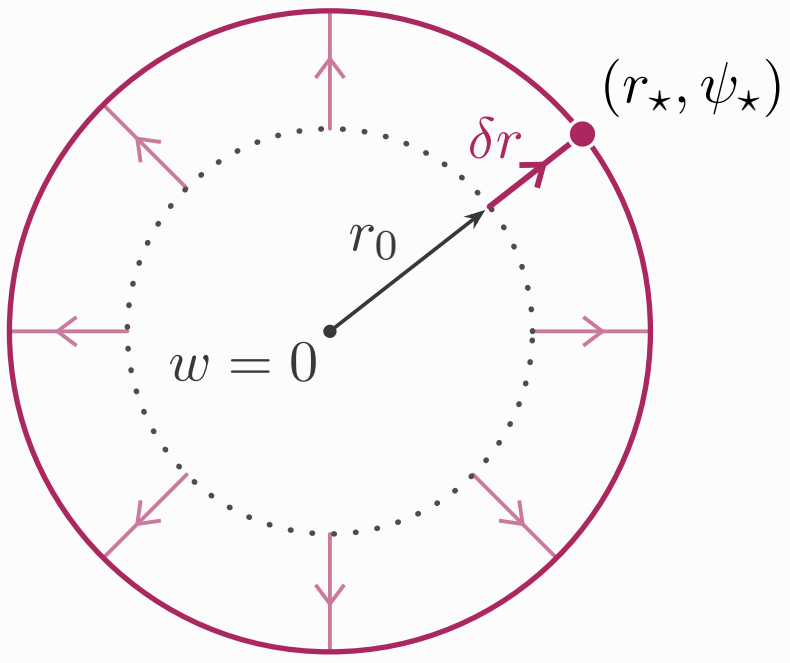

At a stationary point the implicit $r$ dependence of $\psi_\star$ drops out when differentiating~\eqref{eq:local-ring-maximized-coupling}. The force from the applied field is thus a partial derivative with respect to $r$,
holding $S$ and $P$ fixed. Using $V_0'(r_0)=0$, the restoring force at $r_\star=r_0+\delta r$ is $-V_0''(r_0)\,\delta r$ at first order in the shift. To this accuracy a displacement obeying $|\delta r|\ll\min(r_0,1-r_0)$ is determined by
\begin{align}\label{eq:local-ring-radial-displacement}
  \delta r
   =\frac{2y_0\bigl[(1+r_0^2)R+2r_0S\bigr]}
          {V_0''(r_0)(1-r_0^2)^2}+O(F^4) \, .
\end{align}
The denominator is positive, since $V_0''(r_0)=-2T_3h''(r_0)/H(r_0,0,0)^2>0$. For the numerator, $S\geq -R$ gives the lower bound $(1-r_0)^2R>0$ on the expression in square brackets. Thus a sufficiently weak, non-null field displaces the brane outwards
by an amount of order $F^2$, as shown in Fig.~\ref{fig:outward}. Appendix~\ref{app:bosonic-stability} checks stability at the displaced equilibrium, to quadratic order in coupled fluctuations of the brane position and the worldvolume gauge field.

\subsection{ModMax as a brane effective theory with \texorpdfstring{$\gamma$}{gamma} fixed by the ring radius}
\label{subsec:matching-modmax}

For a constant weak field away from the null locus, subsection~\ref{subsec:angular-alignment} determined $\psi_\star$ by extremizing the energy. How fast can a nonconstant field vary before this prescription ceases to give ModMax dynamics on the brane?

The corresponding question for the mechanical rotor in section~\ref{sec:modmax-auxiliary-angle} led to $\Omega\ll\omega_\vartheta$, where $\omega_\vartheta^2=s_\gamma R_{\mathrm o}/I$ follows from~\eqref{eq:modmax-rotor-linearized}. For the angular mode of the brane we make the same small-oscillation expansion,
$\psi(x)=\psi_\star(x)+\delta\psi(x)$. Here $S$ and $P$ fix the position $\psi_\star(x)$ about which we expand, according to~\eqref{eq:local-ring-pinned-angle}. The angular equation from~\eqref{eq:local-ring-light-lagrangian} has the following linear part at lowest order in the field strength:
\begin{align}\label{eq:matching-angular-response}
  (m_\psi^2-\Box)\,\delta\psi
  &=\Box\psi_\star \, ,
\end{align}
where $m_\psi$ is the oscillation mass. It is determined by the curvature in the angular direction of $-\Delta\mathcal L$ in~\eqref{eq:local-ring-angular-cosine}, with the local electromagnetic field held fixed, i.e., at fixed $S$ and $P$,
\begin{align}\label{eq:matching-angular-mass}
  m_\psi^2
  &=-\frac{1}{f_\psi^2}
     \left.\frac{\partial^2\Delta\mathcal L}{\partial\psi^2}\right|_{\psi_\star}
   =\frac{2y_0r_0(1-r_0^2)R}
          {f_\psi^2(1-2r_0\cos\psi_\star+r_0^2)^2}>0 \, .
\end{align}
Denote by $\Omega$ the scale of the time and space variation of the field amplitude $R$ and its angle $\alpha$.
In the regime $\Omega\ll m_\psi$, and with no free angular oscillation added to the solution, we obtain $\delta\psi\simeq\Box\psi_\star/m_\psi^2$. The first nonzero correction thus contains two derivatives of $\psi_\star$. At the order with no derivatives, the replacement $\psi(x)=\psi_\star(x)$ is sufficient in the probe action, the values of $S(x)$ and $P(x)$ at $x$ specifying where to evaluate it.

The point $\psi_\star$ on the brane ring corresponds to $\vartheta=\alpha$ on the coupling circle. Hence, just as in~\eqref{eq:modmax-auxiliary-saddle}, the projection onto the rotor has its full length, $S\cos\alpha+P\sin\alpha=R$. The angular term in~\eqref{eq:local-ring-angular-cosine} then gives the following gauge Lagrangian at leading order,
\begin{align}\label{eq:matching-adiabatic-gauge-lagrangian}
  \mathcal L_{\mathrm{gauge}}^{(0)}(F)
  &=\frac{y_0}{1-r_0^2}
    \left[(1+r_0^2)S+2r_0\sqrt{S^2+P^2}\right] \, .
\end{align}
Since both invariants are quadratic in $F$, the rescaling $\widehat F_{\mu\nu}=\sqrt{y_0}\,F_{\mu\nu}$ absorbs the overall factor~$y_0$ and gives
\begin{align}\label{eq:matching-adiabatic-gauge-lagrangian-rescaled}
  \mathcal L_{\mathrm{gauge}}^{(0)}(\widehat{F})
  &=\frac{1}{1-r_0^2}
    \left[(1+r_0^2)\widehat{S}+2r_0\sqrt{\widehat{S}^2+\widehat{P}^2}\right] \, , 
\end{align}
where $\widehat{S}\coloneqq y_0 S$ and $\widehat{P}\coloneqq y_0 P$.
Matching the worldvolume Lagrangian to its ModMax form~\eqref{eq:modmax-action}, we obtain the relation between the radius $r_0$ of the brane ring and the deformation parameter $\gamma$:\footnote{Since $0<r_0<1$, this gives $\gamma>0$, so the resulting theory automatically lies in the causal range $\gamma\geq0$ of ModMax~\cite{Bandos:2020jsw}. The sign follows from the stability of the probe. Had the brane sat at the maximum of the angular potential $-\Delta\mathcal L$, the same matching would have given ModMax with $\gamma\to-\gamma$.}
\begin{align}\label{eq:matching-gamma-radius}
  r_0=\tanh\frac{\gamma}{2} \quad \Longleftrightarrow \quad \gamma=\log\!\left(\frac{1+r_0}{1-r_0}\right)\, . 
\end{align}
The distance formula~\eqref{eq:modmax-axion-dilaton-distance} identifies this logarithm with the hyperbolic radius of the circle traced by the axion--dilaton along the brane ring,
\begin{align}\label{eq:matching-hyperbolic-radius}
  \gamma = 
  d_{\mathbb H}\!\left(\mathrm{i}y_0,\,
    \tau_{\mathrm{IIB}}(r_0e^{\mathrm{i}\psi})\right) \, .
\end{align}
For $r_0\to0$ the circle traced by the axion--dilaton shrinks to the point $\mathrm{i}y_0$, so that $\sinh\gamma$, the coefficient of the square root in~\eqref{eq:modmax-action}, vanishes.
At this order the limiting gauge theory is therefore Maxwell.\footnote{
To approach Maxwell theory ($r_0 \to 0 $), we should also take the weak-field limit $R\to0$. Indeed, as $b\downarrow b_c$ we have $V_0''(r_0)\propto r_0^2$, so~\eqref{eq:local-ring-radial-displacement} gives $\delta r\propto R/r_0^2$, and $|\delta r|\ll r_0$ requires $y_0H_c^2R/(T_3J_0L^2)\ll r_0^3$. The Maxwell term survives this limit. For example, take $r_0\to0$ with $\widehat{F}/r_0^2$ fixed. Since all terms are quadratic in $\widehat{F}$, the Lagrangian is $\widehat{S} + 2r_0 \sqrt{\widehat{S}^2+\widehat{P}^2} + O(r_0^2 \widehat{F}^2)$. 
Along this scaling, the leading term in the gauge Lagrangian is the Maxwell term, with the ModMax term as its leading correction.} For $r_0>0$ there is also a geometrical interpretation of duality. In subsection~\ref{subsec:iib-em-duality} we shall see that an electric--magnetic duality rotation of the gauge field moves the probe along the ring at fixed $\gamma$.

\paragraph*{Regime of validity.}
Once $\gamma>0$ has been chosen, how much freedom is left in the bulk parameters? Independently of the conditions on the worldvolume field we must satisfy three requirements for the supergravity and probe descriptions.
\begin{itemize}
\item \emph{Weak string coupling.}
On going around the ring, the string coupling in~\eqref{eq:local-ring-gauge-couplings} takes its largest value at $\psi=\pi$. Expressing this value in terms of the radius by~\eqref{eq:matching-gamma-radius}, we find the following bound if string loops are to be negligible even at the point of largest coupling,
\begin{align}
  \max_\psi e^{\phi(r_0,\psi)}
  =\frac{1+r_0}{y_0(1-r_0)}
  =\frac{e^\gamma}{y_0}\ll1 \, .
\end{align}

\item \emph{Small string-frame curvature.}
The curvature radius of the string-frame metric must be large compared with the string length throughout a neighborhood of the ring. In terms of the Einstein-frame metric~\eqref{eq:probe-warped-metric}, this requires
\begin{align}
  G^{\mathrm s}=e^{\phi/2}G^{\mathrm E}\, ,\quad
  \alpha'\bigl|\operatorname{Riem}(G^{\mathrm s})\bigr|\ll1 \, .
\end{align}

\item \emph{Small probe backreaction.}
The localized brane source in the Einstein equation is proportional to $\kappa_{10}^2T_3$~\cite[Eqs.~(2.10) and~(2.18)]{Giddings:2001yu}, with $\kappa_{10}$ denoting the gravitational coupling in ten dimensions. Since the brane has six transverse directions, the local Green function falls off as the inverse fourth power of the distance. Backreaction is therefore negligible at distances of order $L$ from the brane provided
\begin{align}
  \frac{\kappa_{10}^2T_3}{L^4}\ll1 \, .
\end{align}
\end{itemize}

For any fixed $\gamma>0$ we first choose $y_0\gg e^\gamma$. All three conditions then hold in the following limit with $\alpha'$ kept fixed,
\begin{align}
  \frac{L}{\sqrt{\alpha'}}\longrightarrow\infty\, ,\quad
  bL^2\, , \quad J_0L^2\, ,\quad H_c\, ,\quad y_0
  \quad\text{fixed}.
\end{align}
At fixed $w,u/L,v/L$, the warp factor in~\eqref{eq:local-ring-explicit-warp} depends only on the parameters held constant in this limit. In particular, $J_0/b$ fixes the ring radius $r_0$ through~\eqref{eq:local-ring-radius} and thus determines $\gamma$. The string-frame curvature close to the ring is of order $L^{-2}$. At distances comparable to $L$, the backreaction of the brane is of order $L^{-4}$.

We next take $L$ large but keep it finite, and switch on a weak, non-null field. The inertia in~\eqref{eq:local-ring-free-rotor} and the restoring force in~\eqref{eq:matching-angular-mass} set $m_\psi^2\propto R/L^2$ when $\alpha$ is fixed. If the variation scale $\Omega$ is much smaller than $m_\psi$ and each of the five normal-mode masses, the leading gauge action takes the form~\eqref{eq:modmax-action}.

For any fixed $0<r_0<1$, take $L$ finite and large enough to meet the bulk conditions above. On the classical probe the conditions for both a weak field and adiabatic motion can then be written as
\begin{align}
  (\Omega L)^2 \ll \frac{y_0R}{T_3} \ll 1\, , \quad 
  \frac{H_{\star} e^{-\phi_\star}(E^2+B^2)}{T_3} \ll 1\, .
\end{align}
Here $\Omega$ is bounded by the characteristic frequencies and wavenumbers of the full electromagnetic field, and $E$ and $B$ are the electric and magnetic fields on the brane. In this regime the leading gauge Lagrangian on the brane is~\eqref{eq:matching-adiabatic-gauge-lagrangian}.

\subsection{Electric--magnetic duality and the warped type IIB background}
\label{subsec:iib-em-duality}
The classical ModMax equations admit $\SO(2)$ electric--magnetic duality rotations at fixed $\gamma$~\cite{Bandos:2020jsw}; see~\cite{Gaillard:1981rj,Gibbons:1995cv} for the general theory of duality rotations in nonlinear electrodynamics. In our construction, the anti-D3-brane inherits its gauge couplings from the bulk axion and dilaton at its position on the ring. For a D3-brane in a general background, the worldvolume action is invariant under electric--magnetic duality combined with an $\SL(2,\mathbb R)$ transformation of the bulk fields~\cite{Tseytlin:1996it,Green:1996qg}. A natural question is whether the electric--magnetic dual of a probe configuration is again a probe configuration in the same type IIB background. The duality rotation leaves $\gamma$ unchanged, so by~\eqref{eq:matching-gamma-radius} the dual brane must lie on the same ring. We therefore first find the point on this ring at which the couplings~\eqref{eq:local-ring-gauge-couplings} coincide with the duality-transformed ones. A duality transformation in classical type IIB supergravity generally changes the axion--dilaton profile and mixes the three-form fluxes $F_3$ and $H_3$~\cite{Tseytlin:1996it,Giddings:2001yu}. We show that combining this transformation with a rotation of the internal coordinates preserves the local warped solution we constructed.

In the normalization of $F$ used in~\eqref{eq:probe-leading-action}, the coefficients of $P$ and $S$ define the complex gauge coupling on the anti-D3-brane,
\begin{align}\label{eq:symmetry-probe-coupling}
  \tau_{\mathrm{em}}
  &\coloneqq -C_0+\mathrm{i}e^{-\phi}
   =-\overline{\tau_{\mathrm{IIB}}(w)}
   =\mathrm{i}y_0\,\frac{1+\bar w}{1-\bar w} \, ,
\end{align}
where the last equality follows from~\eqref{eq:local-ring-axion-dilaton}. Reflection across the imaginary axis preserves the circle in~\eqref{eq:matching-hyperbolic-radius}, so $\tau_{\mathrm{em}}$ also lies at hyperbolic distance $\gamma$ from $\mathrm{i}y_0$. The $\SL(2,\mathbb R)$ transformations preserving this circle form the $\SO(2)$ subgroup that fixes its center~\cite{Gibbons:1995ap,Lechner:2022qhb}. Writing $\eta$ for the duality angle, we parametrize this $\SO(2)$ action as
\begin{align}\label{eq:symmetry-probe-duality}
  \tau_{\mathrm{em}}'
  &=\frac{\tau_{\mathrm{em}}\cos\eta+y_0\sin\eta}
          {\cos\eta-y_0^{-1}\tau_{\mathrm{em}}\sin\eta} \, .
\end{align}

To read off the new brane position, we invert~\eqref{eq:symmetry-probe-coupling}. The transformation~\eqref{eq:symmetry-probe-duality} then acts on the disk coordinate as
\begin{align}\label{eq:symmetry-disk-rotation}
  \bar w'
  &=\frac{\tau_{\mathrm{em}}'-\mathrm{i}y_0}
          {\tau_{\mathrm{em}}'+\mathrm{i}y_0}
   =e^{2\mathrm{i}\eta}
    \frac{\tau_{\mathrm{em}}-\mathrm{i}y_0}
         {\tau_{\mathrm{em}}+\mathrm{i}y_0}
   =e^{2\mathrm{i}\eta}\bar w \, .
\end{align}
The transformed point has angular coordinate $\psi'=\psi-2\eta\pmod{2\pi}$ on the original ring.
For $\eta=\pi/2$, the two positions found in subsection~\ref{subsec:angular-alignment} for purely electric and purely magnetic fields are interchanged.

At leading order in the weak-field expansion, the gauge Lagrangian in \eqref{eq:local-ring-light-lagrangian} is $\mathcal L_{\mathrm{gauge}}=e^{-\phi}S-C_0P$, with both bulk scalars evaluated at $(r_0,\psi)$. Varying the field strength at
fixed $\psi$ gives
\begin{align}\label{eq:symmetry-constitutive-tensor}
  G^{\mu\nu}
  &\coloneqq -2\frac{\partial\mathcal L_{\mathrm{gauge}}}
                     {\partial F_{\mu\nu}}
   =e^{-\phi}F^{\mu\nu}-C_0\widetilde F^{\mu\nu} \, .
\end{align}
The equation of motion and the Bianchi identity are $\partial_\mu G^{\mu\nu}=0$ and $\partial_\mu\widetilde F^{\mu\nu}=0$, respectively. These equations transform as a doublet under axion--dilaton duality~\cite[Sec.~2]{Gibbons:1995ap}. In our conventions, the matrix in~\eqref{eq:symmetry-probe-duality} acts on the field strengths as
\begin{align}\label{eq:symmetry-field-strength-doublet}
  \begin{pmatrix} G'^{\mu\nu} \\ \widetilde F'^{\mu\nu} \end{pmatrix}
  &=
  \begin{pmatrix}
    \cos\eta & y_0\sin\eta \\
    -y_0^{-1}\sin\eta & \cos\eta
  \end{pmatrix}
  \begin{pmatrix} G^{\mu\nu} \\ \widetilde F^{\mu\nu} \end{pmatrix} \, .
\end{align}
Since $\eta$ is constant, both primed tensors remain divergence-free, even when $\psi$ varies over the worldvolume.

It remains to check that $F'$ and $G'$ obey the constitutive relation~\eqref{eq:symmetry-constitutive-tensor} with the couplings evaluated at $\psi'=\psi-2\eta$. To obtain the relation between $G'$ and $F'$, take the Hodge dual of the second row in~\eqref{eq:symmetry-field-strength-doublet}. In our signature $\widetilde{\widetilde F}=-F$, so we find
\begin{align}\label{eq:symmetry-transformed-field-strength}
  F'^{\mu\nu}
  &=\left(\cos\eta+\frac{C_0}{y_0}\sin\eta\right)F^{\mu\nu}
    +\frac{e^{-\phi}}{y_0}\sin\eta\,\widetilde F^{\mu\nu} \, .
\end{align}
To evaluate~\eqref{eq:symmetry-constitutive-tensor} on the displaced brane, we take the couplings at $\psi'=\psi-2\eta$ and substitute $F'$ and its Hodge dual. The couplings follow from the real and imaginary parts of~\eqref{eq:symmetry-probe-duality}, giving
\begin{align}\label{eq:symmetry-constitutive-consistency}
  e^{-\phi(r_0,\psi')}F'^{\mu\nu}
    -C_0(r_0,\psi')\widetilde F'^{\mu\nu}
  &=\cos\eta\,G^{\mu\nu}+y_0\sin\eta\,\widetilde F^{\mu\nu}
   =G'^{\mu\nu} \, .
\end{align}
With the couplings at the new brane position, $F'$ therefore obeys the Bianchi identity and the gauge field equation.\footnote{The dual configuration is again a stable equilibrium. Writing $\Delta\mathcal L=\operatorname{Im}[\tau_{\mathrm{em}}(S+\mathrm{i}P)]$, \eqref{eq:symmetry-transformed-field-strength} gives $S'+\mathrm{i}P'=\Lambda^2(S+\mathrm{i}P)$ with $\Lambda=\cos\eta-y_0^{-1}\tau_{\mathrm{em}}\sin\eta$, and~\eqref{eq:symmetry-probe-duality} gives $\partial_\psi\tau_{\mathrm{em}}|_{\psi'}=\Lambda^{-2}\,\partial_\psi\tau_{\mathrm{em}}|_{\psi}$. The angular force $\operatorname{Im}[\partial_\psi\tau_{\mathrm{em}}(S+\mathrm{i}P)]$ therefore vanishes at $\psi'$ whenever it vanishes at $\psi$. For $R>0$ it has only two zeros on the ring, the maximum and the minimum of $\Delta\mathcal L$, and the map is continuous in $\eta$ and is the identity at $\eta=0$, so the maximum is mapped to the maximum.}

We now ask whether the probe at $\psi$ and its dual at $\psi'=\psi-2\eta$ sit in the same warped IIB background. If the coordinates $(w,u,v)$ are held fixed, the bulk duality acts nontrivially on the axion--dilaton and mixes $F_3$ and $H_3$~\cite{Schwarz:1983qr,Giddings:2001yu}. We can compensate for this by rotating the $w$ and $u$ planes. As we verify below, this rotation also leaves the metric and the self-dual five-form invariant.

Let $M_\eta$ stand for the matrix of~\eqref{eq:symmetry-field-strength-doublet}, which acts by the fractional linear transformation~\eqref{eq:symmetry-probe-duality}. Owing to the conjugation in $\tau_{\mathrm{em}}=-\overline{\tau_{\mathrm{IIB}}}$, the bulk element corresponding to the probe rotation $M_\eta$ has the opposite angle,
\begin{align}\label{eq:symmetry-bulk-duality}
  \tau_{\mathrm{IIB}}
  &\longmapsto
     \frac{\tau_{\mathrm{IIB}}\cos\eta-y_0\sin\eta}
          {\cos\eta+y_0^{-1}\tau_{\mathrm{IIB}}\sin\eta} \, ,
  \quad
  \binom{C_2}{B_2}\longmapsto M_{-\eta}\binom{C_2}{B_2} \, .
\end{align}
For the complex potential $\mathcal C_2=C_2-\mathrm{i}y_0 B_2$ of~\eqref{eq:local-ring-complex-potential} the rotation is simply
$\mathcal C_2\mapsto e^{-\mathrm{i}\eta}\mathcal C_2$. That is, $\mathcal C_2$ carries charge $-1$ under the duality rotation.

We compensate by the internal rotation
\begin{align}\label{eq:symmetry-internal-rotation}
  R_\eta(w,u,v)&=(e^{2\mathrm{i}\eta}w,e^{\mathrm{i}\eta}u,v) \, .
\end{align}
In~\eqref{eq:local-ring-axion-dilaton}, rotating $w$ gives
\begin{align}\label{eq:symmetry-bulk-scalar}
  R_\eta^*\tau_{\mathrm{IIB}}
  &=\tau_{\mathrm{IIB}}(e^{2\mathrm{i}\eta}w)
   =M_\eta\cdot\tau_{\mathrm{IIB}}(w) \, ,
\end{align}
which cancels the action of $M_{-\eta}$ in~\eqref{eq:symmetry-bulk-duality}. The rotation of $u$ compensates the phase of $\mathcal C_2$. To find the phase from the coordinates, use~\eqref{eq:local-ring-flux-functions}. The function $a$ acquires a factor $e^{2\mathrm{i}\eta}$. In contrast, $c$ depends only on $|w|$ and so is unchanged. The two-form $\beta=\mathrm{d}\bar u\wedge\mathrm{d}v$ brings in a factor $e^{-\mathrm{i}\eta}$. The two terms in the potential therefore transform as follows,
\begin{align}\label{eq:symmetry-bulk-two-form}
  R_\eta^*\mathcal C_2
  &=A_{\mathrm f}\bigl[(e^{2\mathrm{i}\eta}a)(e^{-\mathrm{i}\eta}\beta)
      +\bar c\,e^{\mathrm{i}\eta}\bar\beta\bigr]
   =e^{\mathrm{i}\eta}\mathcal C_2 \, .
\end{align}
Both terms carry charge $+1$. The phase from the coordinate rotation thus cancels the phase $e^{-\mathrm{i}\eta}$ from the duality transformation. Since the exterior derivative commutes with the pullback, $\mathrm d\mathcal C_2=F_3-\mathrm{i}y_0H_3$ is also invariant under the combined operation. The combined operation therefore preserves $F_3$ and $H_3$, and hence both $G_3=F_3-\tau_{\mathrm{IIB}}H_3$ and the D3-charge density $H_3\wedge F_3$.

The rotation $R_\eta$ leaves $|w|$, $|u|$ and $|v|$ invariant and therefore preserves the warp factor~\eqref{eq:local-ring-explicit-warp} as well as each term in the internal metric~\eqref{eq:local-ring-internal-metric}. The rotation is therefore an orientation-preserving
isometry of the warped Einstein-frame metric~\eqref{eq:probe-warped-metric}. The pullback commutes with $\star_{10}$, and thus also preserves $\widetilde F_5=(1+\star_{10})[\mathrm d(H^{-1})\wedge\mathrm{vol}_4]$. Also, the $\SL(2,\mathbb R)$ transformation itself leaves the Einstein-frame metric and the five-form invariant~\cite{Giddings:2001yu}.

On the ring, the pullback gives 
\begin{align}\label{eq:symmetry-ring-pullback}
  (R_\eta^*\tau'_{\mathrm{IIB}})(r_0,\psi)
   =\tau'_{\mathrm{IIB}}(r_0,\psi+2\eta)
   =\tau_{\mathrm{IIB}}(r_0,\psi) \, ,
\end{align}
so the dual probe sits at $\psi'=\psi-2\eta$. In this local warped solution a classical ModMax duality rotation of the worldvolume field moves the anti-D3-brane along its original ring at fixed
$\gamma$.\footnote{The continuous rotation uses the classical $\SL(2,\mathbb R)$ symmetry of type IIB supergravity. In string theory the integral $(p,q)$ string charge lattice restricts $M_{-\eta}$ to elements of $\SL(2,\mathbb Z)$~\cite{Schwarz:1995dk}.}

\section{Conclusions and open questions}
\label{sec:conclusions}

In this paper, we explicitly constructed a local warped background of type IIB supergravity in which a probe anti-D3-brane realizes classical ModMax electrodynamics. In this background, the five modes normal to the ring are massive, and we can identify the angular mode with the compact rotor field. A weak, non-null worldvolume field pins this angle and shifts the brane outward by $O(F^2)$ to a stable equilibrium. Eliminating the rotor field in the adiabatic limit gives the ModMax square root $\sqrt{S^2+P^2}$. Moreover, the deformation parameter $\gamma=\log[(1+r_0)/(1-r_0)]$ has the interpretation of a hyperbolic radius, namely that of the axion--dilaton circle. In particular, we recover Maxwell theory in the limit $r_0\to0$, where the ring shrinks to a point. Finally, we showed that electric--magnetic duality rotates the worldvolume field and shifts the brane along the ring while leaving the warped type IIB background invariant.

Our construction suggests several directions for future work. The first is to lift the construction to M-theory. One way is to compactify a spatial direction of the anti-D3-brane worldvolume and T-dualize along that direction. This gives an anti-D2-brane, which in turn lifts to an anti-M2-brane. The Wilson line around the original circle and the scalar dual to the three-dimensional photon then give the two coordinates of the anti-M2-brane on the M-theory torus. Another possibility, if a suitable transverse circle exists, is to use the D3/M5 correspondence. The probe would then be a five-brane wrapped on a two-torus with four worldvolume directions left noncompact, and the IIB axion--dilaton would specify the complex structure of the torus~\cite{Berman:1998va}. Since a six-dimensional conformal chiral two-form theory reduces to four-dimensional ModMax~\cite{Bandos:2020hgy}, one may ask whether the wrapped five-brane also reproduces the rotor mechanism found here.

The second open question is whether the supersymmetric extension of ModMax~\cite{Bandos:2021rqy} can be realized on the anti-D3-brane. In deriving the gauge action we used the bosonic probe action and left the brane fermions out of the calculation. Keeping these fermions, one could first work out which are light in a weak worldvolume field and then compare their photon couplings with the ones for the ModMax photino.

\section*{{\Large Acknowledgments}}

The work of N.\,K. on this paper was supported by the Japan Society for the Promotion of Science (JSPS) through KAKENHI Grant No.~JP24KJ0157. The work of K.\,Y. was supported in part by JSPS KAKENHI Grant Nos.~JP22H05115 and 25K07313 and by the Asahipen Hikari Foundation and the Daiwa Anglo-Japanese Foundation.

\appendix

\section{Stability of the probe equilibrium under bosonic fluctuations}
\label{app:bosonic-stability}

In section~\ref{sec:iib-d3-probes}, we solved the classical equations of motion of type IIB supergravity and found a local warped background in which the zero-field anti-D3 probe potential has a ring of minima. Turning on a weak, constant, non-null electromagnetic field selects an angular position and shifts the equilibrium slightly outward. In this appendix, we expand the bosonic probe action about this shifted equilibrium, allowing both the brane position and the worldvolume gauge field to fluctuate. We show that the quadratic Hamiltonian is nonnegative for all physical fluctuations, so the probe equilibrium is stable at this order.

We fix the constant worldvolume field strength $F^{(0)}=\mathrm{d}A^{(0)}$ and expand about the equilibrium $w=r_\star e^{\mathrm{i}\psi_\star}$, $u=v=0$. At leading order the angular position $\psi_\star$ and change of radius $\delta r = r_\star-r_0$ are given by~\eqref{eq:local-ring-pinned-angle} and~\eqref{eq:local-ring-radial-displacement},
respectively. We parametrize the fluctuations of the position and gauge potential as
\begin{align}\label{eq:stability-fluctuations}
\begin{aligned}
  w(x)&=\bigl(r_\star+\xi^r(x)\bigr)
         e^{\mathrm{i}[\psi_\star+\xi^\psi(x)]}\, ,\\
  u(x)&=\xi^1(x)+\mathrm{i}\xi^2(x)\, ,\quad
  v(x)=\xi^3(x)+\mathrm{i}\xi^4(x)\, ,\\
  A_\mu(x)&=A_\mu^{(0)}(x)+a_\mu(x)\, ,\\
  F_{\mu\nu}(x)&=F_{\mu\nu}^{(0)}+f_{\mu\nu}(x)\, , \quad
  f_{\mu\nu}=\partial_\mu a_\nu-\partial_\nu a_\mu \, .
\end{aligned}
\end{align}
Of these perturbations $\xi^\psi$ is tangent to the circle of radius $r_\star$, while $\xi^r,\xi^1,\cdots,\xi^4$ are normal to it. For the electric and magnetic parts of the perturbation we use $e_i\coloneqq f_{0i}$ and $b_i \coloneqq \tfrac12\epsilon_{ijk}f_{jk}$.

Since $F^{(0)}$ is non-null, we can choose a Lorentz frame in which $\mathbf E_0$ and $\mathbf B_0$ are parallel, i.e. $\mathbf E_0=E\hat{\mathbf e}_3$ and $\mathbf B_0=B\hat{\mathbf e}_3$. In this frame $R=\sqrt{S^2+P^2}=(E^2+B^2)/2$. Substituting~\eqref{eq:stability-fluctuations} into the probe action~\eqref{eq:probe-dbi-wz-action} and expanding about the stationary point gives the quadratic Lagrangian, up to total derivatives,
\begin{align}\label{eq:stability-quadratic-lagrangian}
\begin{aligned}
  \mathcal L^{(2)}=\Bigg[&
  \frac{T_3\widetilde g_{mn}}{2v_\perp}
   \bigl(\dot\xi^m\dot\xi^n-\partial_3\xi^m\partial_3\xi^n
     -v_\perp^2\nabla_\perp\xi^m\cdot\nabla_\perp\xi^n\bigr)\\
  &+\frac{e^{-\phi}}{2q}
    \bigl(|\mathbf e_\perp|^2+e_3^2/v_\perp^2
          -|\mathbf b_\perp|^2-v_\perp^2 b_3^2\bigr)
    +\left(\frac{He^{-2\phi}EB}{T_3q}-C_0\right)\mathbf e\cdot\mathbf b\\
  &+\xi^m e_3\,\partial_m\!\left(\frac{e^{-\phi}E}{v_\perp}-C_0B\right)
    -\xi^m b_3\,\partial_m\!\left(e^{-\phi}v_\perp B+C_0E\right)\\
  &-\frac12\xi^m\xi^n\,\partial_m\partial_n
       \left(\frac{T_3}{H}(1+q)+C_0EB\right)\Bigg]_\star .
\end{aligned}
\end{align}
Here $\perp$ denotes spatial directions $1,2$, and
\begin{align}
  q(Y;E,B)\coloneqq \sqrt{\left(1-\frac{He^{-\phi}E^2}{T_3}\right)
           \left(1+\frac{He^{-\phi}B^2}{T_3}\right)}\,  ,\quad
  v_\perp \coloneqq \frac{1-He^{-\phi}E^2/T_3}{q}\, . 
\end{align}
The derivatives with respect to $Y^m=(r,\psi,\Re u,\Im u,\Re v,\Im v)$ are taken at fixed $E,B$ before evaluating the brackets at the equilibrium.

To perform the Legendre transformation of~\eqref{eq:stability-quadratic-lagrangian}, it is convenient to introduce the static-embedding Lagrangian density $-\mathcal U$,\footnote{The probe equilibrium is obtained by varying $\mathcal{U}$ at
fixed $E,B$. Equivalently, the Legendre-transformed Hamiltonian
density $\mathcal H$ is stationary at fixed electric flux density
$D$ and magnetic field $B$, since
$\left.\partial_{Y^m}\mathcal H\right|_{D,B}
 = \left.\partial_{Y^m}\mathcal{U}\right|_{E,B}$.} where
\begin{align}\label{eq:stability-static-density}
\begin{aligned}
  \mathcal U(Y;E,B)
  &\coloneqq -\left.\mathcal L_{\overline{\mathrm{D3}}}
      \right|_{\partial_\mu Y^m=0,\,F=F^{(0)}}\\
  &=\frac{T_3}{H(Y)}\bigl[1+q(Y;E,B)\bigr]+C_0(Y)EB \, .
\end{aligned}
\end{align}
We differentiate treating $Y^m$, $E$, and $B$ as independent, and set $Y=Y_\star$ afterwards.
With the convention $\partial_m\coloneqq\partial/\partial Y^m$ this gives the following mixed derivatives for use in the Hamiltonian,
\begin{align}\label{eq:stability-mixed-derivatives}
\begin{aligned}
  \mathcal U_{mE}
  &\coloneqq \frac{\partial^2\mathcal U}{\partial Y^m\,\partial E}
   = B\,\partial_m C_0
     -E\,\partial_m\!\left(\frac{e^{-\phi}}{v_\perp}\right),\\
  \mathcal U_{mB}
  &\coloneqq \frac{\partial^2\mathcal U}{\partial Y^m\,\partial B}
   = E\,\partial_m C_0
     +B\,\partial_m\!\left(e^{-\phi}v_\perp\right),\\
  \mathcal U_{EB}
  &\coloneqq \frac{\partial^2\mathcal U}{\partial E\,\partial B}
   = C_0-\frac{He^{-2\phi}EB}{T_3q}.
\end{aligned}
\end{align}

Using $e_i=\dot a_i-\partial_i a_0$, we obtain the momenta conjugate to $\xi^m$ and $a_i$,
\begin{align}\label{eq:stability-canonical-momenta}
\begin{aligned}
  p_m &\coloneqq \frac{\partial\mathcal L^{(2)}}{\partial\dot\xi^m}
       =\left[\frac{T_3}{v_\perp}\widetilde g_{mn}\right]_\star\dot\xi^n,\\
  \boldsymbol\pi_\perp
      &\coloneqq \frac{\partial\mathcal L^{(2)}}{\partial\dot{\mathbf a}_\perp}
       =\left[\frac{e^{-\phi}}{q}\,\mathbf e_\perp
                    -\mathcal U_{EB}\mathbf b_\perp\right]_\star,\\
  \pi_3 &\coloneqq \frac{\partial\mathcal L^{(2)}}{\partial\dot a_3}
       =\left[\frac{e^{-\phi}}{qv_\perp^2}\,e_3
                    -\mathcal U_{EB}b_3-\mathcal U_{mE}\xi^m\right]_\star .
\end{aligned}
\end{align}
The momentum conjugate to $a_0$ vanishes, and varying $a_0$ imposes Gauss's law,
\begin{align}\label{eq:stability-gauss-law}
  \pi^0\coloneqq\frac{\partial\mathcal L^{(2)}}{\partial\dot a_0}=0\, , 
  \quad \partial_i\pi_i=0 \, .
\end{align}
Dropping the spatial boundary term, we obtain the physical Hamiltonian on this constraint surface,
\begin{align}\label{eq:stability-quadratic-hamiltonian}
\begin{aligned}
 H_{\mathrm{phys}}^{(2)}
 &=\left.\int\mathrm d^3x\,\bigl(p_m\dot\xi^m+\pi_i\dot a_i
                        -\mathcal L^{(2)}\bigr)\right|_{\partial_i\pi_i=0}\\
 &=\int\mathrm d^3x\,\Bigg[
 \frac{v_\perp}{2T_3}\,\widetilde g^{mn}p_m p_n
 +\frac{T_3\widetilde g_{mn}}{2v_\perp}
   \bigl(\partial_3\xi^m\partial_3\xi^n
        +v_\perp^2\nabla_\perp\xi^m\cdot\nabla_\perp\xi^n\bigr)\\
 &\qquad+\frac{q e^\phi}{2}\Bigl(
     |\boldsymbol\pi_\perp+\mathcal U_{EB}\mathbf b_\perp|^2
     +v_\perp^2\bigl(\pi_3+\mathcal U_{EB}b_3
                         +\mathcal U_{mE}\xi^m\bigr)^2\Bigr)\\
 &\qquad+\frac{e^{-\phi}}{2q}
     \bigl(|\mathbf b_\perp|^2+v_\perp^2 b_3^2\bigr)
   +\mathcal U_{mB}\xi^m b_3
   +\frac12\mathcal M_{mn}\xi^m\xi^n\Bigg]_\star .
\end{aligned}
\end{align}
The mass matrix for the embedding fluctuations is the position Hessian at fixed $E,B$,
\begin{align}\label{eq:stability-mass-matrix}
  \mathcal M_{mn}
  \coloneqq\left[\frac{\partial^2\mathcal U}{\partial Y^m\,\partial Y^n}\right]_\star
  =\left[\partial_m\partial_n
       \left(\frac{T_3}{H}(1+q)+C_0EB\right)\right]_\star \, .
\end{align}

For a sufficiently weak electromagnetic field, $q$ and $v_\perp$ are positive. The terms quadratic in the momenta, the scalar gradient terms, and the $|\mathbf b_\perp|^2$ term in~\eqref{eq:stability-quadratic-hamiltonian} are therefore nonnegative. Completing the square in $b_3$ gives
\begin{align}\label{eq:stability-magnetic-square}
\begin{aligned}
 &\left[\frac{e^{-\phi}v_\perp^2}{2q}b_3^2
        +\mathcal U_{mB}\xi^m b_3\right]_\star
        +\frac12\mathcal M_{mn}\xi^m\xi^n\\
 &\quad=\left[\frac{e^{-\phi}v_\perp^2}{2q}
     \left(b_3+\frac{q e^\phi}{v_\perp^2}\mathcal U_{mB}\xi^m\right)^2
     \right]_\star
    +\frac12\left(\mathcal M_{mn}
        -\left[\frac{q e^\phi}{v_\perp^2}
                 \mathcal U_{mB}\mathcal U_{nB}\right]_\star
      \right)\xi^m\xi^n .
\end{aligned}
\end{align}
It remains to show that the matrix multiplying $\xi^m\xi^n/2$ in the
last term of~\eqref{eq:stability-magnetic-square} is positive definite.
We fix $b>b_c$ and take $R$ to be small and positive.

Consider the component $m=n=r$ first. At the radial minimum $r_0$ we have $V_0''(r_0)>0$. The three estimates $\mathcal U=2T_3/H+O(R)$, $r_\star-r_0=O(R)$, and $\mathcal U_{rB}=O(\sqrt R)$, the last from~\eqref{eq:stability-mixed-derivatives}, then give for this component
\begin{align}
 \mathcal M_{rr}
 -\left[\frac{q e^\phi}{v_\perp^2}(\mathcal U_{rB})^2\right]_\star
 =V_0''(r_0)+O(R)>0 \, .
\end{align}

For $m=1,\cdots,4$, the potential $\mathcal U$ depends on the four real coordinates of $u,v$ only through $|u|^2+|v|^2$. At $u=v=0$, this gives $(\mathcal U_{mB})_\star=0$ and $\mathcal M_{mn}=0$ for $n\ne m$. The warp factor~\eqref{eq:local-ring-warp-ansatz} gives the four diagonal entries
\begin{align}
 \mathcal M_{11}=\mathcal M_{22}=\mathcal M_{33}=\mathcal M_{44}
 =\frac{4T_3 b}{H(r_0,0,0)^2}+O(R)>0 \, . 
\end{align}

For $m=n=\psi$, the couplings~\eqref{eq:local-ring-gauge-couplings} and the equilibrium angle~\eqref{eq:local-ring-pinned-angle} give
\begin{align}\label{eq:stability-angular-curvature}
\begin{aligned}
 &\mathcal M_{\psi\psi}
  -\left[\frac{q e^\phi}{v_\perp^2}(\mathcal U_{\psi B})^2\right]_\star\\
 &\quad=\frac{r_0(e^{-\phi})_\star}{(1-r_0^2)^2}
  \left[(1+r_0)^2E^2+(1-r_0)^2B^2-4r_0E^2\right]+O(R^2)\\
 &\quad=\frac{r_0(e^{-\phi})_\star}{(1+r_0)^2}(E^2+B^2)+O(R^2)>0 .
\end{aligned}
\end{align}

For $(m,n)=(r,\psi)$ or $(\psi,r)$, $\mathcal M_{r\psi}=O(R)$ because $2T_3/H$ is independent of $\psi$. Both $\mathcal U_{rB}$ and $\mathcal U_{\psi B}$ are $O(\sqrt R)$ by~\eqref{eq:stability-mixed-derivatives}, so the two off-diagonal entries of the $(r,\psi)$ block are equal to
\begin{align}
 \mathcal M_{r\psi}
 -\left[\frac{q e^\phi}{v_\perp^2}
          \mathcal U_{rB}\mathcal U_{\psi B}\right]_\star
 =O(R).
\end{align}
Using $E^2+B^2=2R$ in~\eqref{eq:stability-angular-curvature}, we obtain the determinant of this block,
\begin{align}\label{eq:stability-radial-angular-determinant}
\begin{aligned}
 &\det\!\begin{pmatrix}
   V_0''(r_0)+O(R) & O(R)\\[2pt]
   O(R) & \dfrac{2r_0(e^{-\phi})_\star}{(1+r_0)^2}\,R+O(R^2)
 \end{pmatrix}\\
 &\quad=\bigl[V_0''(r_0)+O(R)\bigr]
   \left[\frac{2r_0(e^{-\phi})_\star}{(1+r_0)^2}\,R+O(R^2)\right]
   -\bigl[O(R)\bigr]^2\\
 &\quad=\frac{2r_0(e^{-\phi})_\star V_0''(r_0)}{(1+r_0)^2}\,R+O(R^2)\, . 
\end{aligned}
\end{align}
Since $r_0>0$, $(e^{-\phi})_\star>0$, and $V_0''(r_0)>0$, the determinant is positive for sufficiently small $R>0$. The positive $rr$ entry and positive determinant imply that the $(r,\psi)$ block is positive definite. 

Together with the four positive $u,v$ entries, this proves $H_{\mathrm{phys}}^{(2)}\geq0$ for every fluctuation obeying Gauss's law~\eqref{eq:stability-gauss-law}. The shifted equilibrium is therefore stable at quadratic order.

As a check of the low-frequency matching, take $E=0$,
$\mathbf B=B\hat{\mathbf e}_3$, and
$\mathbf k=k\hat{\mathbf e}_1$. At leading weak-field order,~\eqref{eq:stability-quadratic-lagrangian} couples the $a_3$ polarization to the angular fluctuation through $-B(\partial_\psi C_0)_\star\,\xi_\psi\dot a_3$. After canonical normalization, the dispersion relation is
\begin{align}
  (\omega^2-k^2)(\omega^2-k^2-m_\psi^2)-\mu^2\omega^2=0\, , 
  \quad
  \mu=\frac{B(\partial_\psi C_0)_\star}
           {f_\psi\sqrt{(e^{-\phi})_\star}}\, . 
\end{align}
At the magnetic equilibrium $\psi_\star=\pi$, ~\eqref{eq:local-ring-gauge-couplings} and \eqref{eq:matching-angular-mass} give $\mu^2/m_\psi^2=e^{2\gamma}-1$ at this order. The gapped branch therefore has $\omega^2=m_\psi^2+\mu^2$ at $k=0$, while the light branch satisfies
\begin{align}
  \lim_{k\to0}\frac{\omega^2}{k^2}
  =\frac{m_\psi^2}{m_\psi^2+\mu^2}=e^{-2\gamma}.
\end{align}
This agrees with the ModMax dispersion relation for propagation perpendicular to the magnetic background~\cite[Eq.~(48)]{Bandos:2020jsw}.

\bibliographystyle{ytphys}
\def\url#1{\href{#1}{#1}}
\bibliography{ref}

\end{document}